\documentclass[prd,superscriptaddress,nofootinbib,floatfix, 11pt]{revtex4-2}
\usepackage[colorlinks=true,
 linkcolor=blue,
urlcolor=magenta,
citecolor=blue]{hyperref}
\usepackage[utf8]{inputenc}
\usepackage{xcolor}
\usepackage{multirow}
\usepackage[a4paper, left=2.5cm, right=2.5cm, top=2.5cm, bottom=2.5cm]{geometry}
\usepackage[T1]{fontenc}
\usepackage{amsmath,amssymb,amsthm}  
\usepackage{amsfonts}
\usepackage{mathrsfs}  
\usepackage{latexsym,bm}
\usepackage{graphicx}      
\usepackage{wrapfig}    
\usepackage{indentfirst}
\usepackage{slashed}  
\usepackage{units} 
\usepackage{fancybox} 
\usepackage{array}    
\usepackage{tabularx}    
\usepackage{booktabs}    
\usepackage{subcaption}
\usepackage{makecell}
\usepackage{caption}

\newcommand{\beq}{\begin{eqnarray}}
\newcommand{\eeq}{\end{eqnarray}}
\newcommand{\ben}{\begin{enumerate}}
\newcommand{\een}{\end{enumerate}}
\newcommand{\non}{\nonumber\\ }

\allowdisplaybreaks[4]

\begin{document}

\title{\LARGE Probing $\phi$-$\omega$ mixing with semileptonic $D_{(s)}, B$ decays}

\author{Jin-Yang Shen}
\affiliation{School of Physics and Electronics, Hunan University, 410082 Changsha, China}

\author{Shan Cheng}\email[Corresponding author: ]{scheng@hnu.edu.cn}
\affiliation{School of Physics and Electronics, Hunan University, 410082 Changsha, China}
\affiliation{School for Theoretical Physics, Hunan University, 410082 Changsha, China}
\affiliation{Hunan Provincial Key Laboratory of High-Energy Scale Physics and Applications, 410082 Changsha, China}

\author{Di Wang}
\affiliation{Department of Physics, Hunan Normal University, Changsha, 410081, China}

\author{Si-Jia Wen}
\affiliation{Department of Physics, Hunan Normal University, Changsha, 410081, China}

\date{\today} 
	
\begin{abstract}

The $\phi$-$\omega$ mixing offers a clean probe of $SU(3)$ flavor symmetry breaking in the isoscalar vector-meson sector, free from the QCD axial $U(1)_A$ anomaly that complicates $\eta$-$\eta^\prime$ mixing. 
We extract the mixing parameters by combining light-cone sum rule calculations of $D_{(s)}, B \to \omega, \phi$ with the available data on the relevant semileptonic decays, supplemented by constraints from the electromagnetic decays. We obtain a small mixing angle $\varphi = -3.17^{+4.43}_{-3.69}$ Degrees, together with the mass-multiplied longitudinal decay constants $G_n^\parallel = 0.176^{+0.020}_{-0.025}$ GeV$^2$, $G_s^\parallel = 0.225^{+0.009}_{-0.009}$ GeV$^2$, and the transverse decay constants $f_n^\perp(1 {\rm GeV}) = 0.160^{+0.018}_{-0.014}$ GeV, $f_s^\perp(1 {\rm GeV}) = 0.233^{+0.007}_{-0.007}$ GeV. These results are used to predict the OZI-suppressed channels, with ${\cal B}(D_s \to \omega e^+ \nu_e)$ reaching the $10^{-4}$ level, which is promising for near-future measurements and would provide a decisive benchmark to distinguish the weak annihilation mechanism from flavor mixing in these OZI-suppressed decays.

\end{abstract}
	
\maketitle

\newpage

\section{Introduction}\label{sec:introduction}

The superposition principle is a fundamental tenet of quantum mechanics. In hadron physics, its direct manifestation is that the partonic structure of a hadron should encompass contributions from all Fock states with the specified quantum numbers, with the relative weighted amplitude of each Fock state expressed through the hadron's distribution amplitude.  Among these, the $\eta, \eta^\prime$ and $\phi, \omega$ mesons have attracted particular attention. This is because they are all isospin-scalar mesons with zero net flavor quantum numbers, consequently, in addition to contributions from higher Fock states, at the valence-quark level they can receive contributions from wave functions of different flavors, namely, mixing between $n{\bar n} = (u{\bar u} + d{\bar d})/\sqrt{2}$ and $s{\bar s}$.

The $\eta$-$\eta^\prime$ mixing is significant, with a large mixing angle of $\sim 40$ Degree, since it is deeply bound with the QCD axial $U(1)_A$ anomaly \cite{Gan:2020aco}. That means the divergence of the axial vector current is proportional to the topological charge density of the gluon field, and hence the strength of the anomaly is directly determined by the topological fluctuations of the QCD vacuum. This explains the large mass difference between the $\eta$ and $\eta^\prime$ mesons \cite{Witten:1978bc,Leutwyler:1997yr}. The large mixing angle has been successfully applied to diverse phenomena, such as the electromagnetic form factors (FFs) \cite{Feldmann:1997vc,Chai:2025xuz} and the semileptonic decays of heavy mesons \cite{Ball:1995zv,Colangelo:2001cv,Azizi:2010zj,Offen:2013nma,Ball:2007hb,Aliev:2002tra,Duplancic:2015zna,Li:2020ylu,Zhang:2025yeu,Huang:2026hvs}. 
  
The $\phi$-$\omega$ mixing is much simpler, with its focus concentrated on the breaking of $SU(3)$ flavor symmetry. Under ideal mixing, $\phi$ is an $s{\bar s}$ state, while $\omega$ is a pure light-quark state $n{\bar n}$. The actual mixing arises entirely from the mass difference between the strange quark and the light quarks. In this sense, the mixing angle is expected to be small and at about a few degrees \cite{Benayoun:1999fv}. This "simplicity" is precisely one of the reasons it attracts attention. It provides a relatively controllable window for quantifying the details of $SU(3)$ breaking. This is in contrast to $\eta$-$\eta^\prime$ mixing, which is polluted by the chiral enhancement from the twist-three light-cone distribution amplitudes (LCDAs) \cite{Huang:2026hvs,Chai:2024tss,Cheng:2014fwa,SentitemsuImsong:2014plu}, and with $\sigma$-$f_0$ mixing, whose partonic configurations are highly sensitive to the characteristic scales \cite{Cheng:2025fux}. At the phenomenological level, $\phi$-$\omega$ mixing also serves as a diagnostic tool. For example, in the OZI-suppressed semileptonic decays such as $D_s \to \omega l^+ \nu_l$, measuring the branching ratio essentially amounts to determining whether the process is dominated by weak annihilation \cite{Bigi:1993bh,Neubert:1996we,Gronau:2009mp,Ligeti:2010vd,CLEO:2006xbj}, thereby providing key information for understanding the hadronization mechanism and the puzzles in hadronic $B$ meson decays \cite{Berthiaume:2023kmp,Bhattacharya:2026stc,Chai:2026rhh}. 

In this paper, we focus on the study of 
$\phi$-$\omega$ mixing in semileptonic decays of charm and beauty mesons. Using the available branching fractions for $D \to \omega l^+ \nu_l$, $D_s \to \phi l^+\nu_l$ and $B \to \omega l^+ \nu_l$ decays, we fit the mixing angle and the four decay constants of the flavor basis states in these flavor-favored channels by comparing the light-cone sum rules (LCSRs) calculation with the data. In the fit, we also include the electromagnetic widths of $\phi, \omega \to e^+e^-$ decays \cite{Ball:2006eu,Bharucha:2015bzk} as supplement data. To improve the sensitivity to the mixing angle, we further take the experimental upper limits of the OZI-suppressed decays $D \to \phi e^+ \nu_e$ and $D_s \to \omega e^+ \nu_e$ as inputs in the fit. Our result yields a small mixing angle of $- 3.17^{+4.43}_{-3.69}$ Degree, and the decay constants are consistent with those obtained separately from the electromagnetic decays. These results are then used to predict the OZI-suppressed channels. In particular, the Cabibbo-favored channel $D_s \to \omega l^+ \nu_l$ have branching fractions at the level of $10^{-4}$. Hence, the further measurements would serve as a benchmark for settling the issue of $\phi$-$\omega$ mixing. 

The manuscript is structured as follows. The $\phi$-$\omega$ mixing schemes is detailed in Section \ref{sec:mixing}. Sections \ref{sec:semileptonic} and \ref{sec:para-fit} present the LCSRs framework for calculating the $D \to V l^+\nu_l$ decays, where $V = \omega, \phi$  is an isoscalar vector meson, and the extraction of the $\phi$-$\omega$ mixing parameters, respectively. The resulting mixing parameters are then used in the phenomenological discussion of semileptonic decays in Section~\ref{sec:pheno} to discuss the mixing effects. Section~\ref{sec:conclu} contains our summary. In addition, the detailed expressions for the light-cone distribution amplitudes and the heavy-to-light transition form factors are relegated to Appendices \ref{app:LCDAs} and \ref{app:D2VFF-LCSRs}, respectively. 

\section{$\phi$-$\omega$ mixing} \label{sec:mixing}

Under the ideal case, the vector mesons $\omega$ and $\phi$ are pure $\vert n {\bar n} \rangle \equiv (u{\bar u} + d{\bar d})/\sqrt{2}$ state and $\vert s{\bar s} \rangle$ state, respectively. The flavor symmetry is broken by the mass difference between light and strange quarks, which introduces the mixing
\beq \left( \begin{array}{cc} 
\vert \omega \rangle \\ \vert \phi \rangle
\end{array} \right) = U(\varphi) \left( \begin{array}{cc} \vert n{\bar n} \rangle \\ \vert s{\bar s} \rangle \end{array} \right) \equiv U(\varphi) \left( \begin{array}{cc} \vert \phi^n \rangle \\ \vert \phi^s \rangle \end{array} \right), \quad 
U(\varphi) \equiv \left( \begin{array}{cc}
\cos \varphi & -\sin \varphi \\ 
\sin\varphi & \cos \varphi  
\end{array} \right), \label{eq:phi-omega-mixing} \eeq
where $\varphi$ is the mixing angle between the flavor basis states. We define the flavor-distinguished ($q=u,d$ or $s$) decay constants of vector mesons $V = \omega, \phi$, with momentum $p$, polarization vectors $\eta$ and helicities $\lambda = -1, 0 ,1$, as 
\beq \langle 0 \vert J_\mu^q \vert V(p, \lambda) \rangle = m_V f_V^{\parallel, q} \eta_\mu^{(\lambda)}, \quad
\langle 0 \vert J_{\mu\nu}^q \vert V(p, \lambda) \rangle = i f_V^{\perp, q} \left( \eta^{(\lambda)}_\mu p_\nu - \eta^{(\lambda)}_\nu p_\mu \right). \label{eq:decayconst-flvor}\eeq
Here the vector and tensor currents read as $J_\mu = {\bar q} \gamma_\mu q$ and $J_{\mu\nu} = {\bar q} \sigma_{\mu\nu} q$, respectively, with $\sigma_{\mu\nu} = \frac{i}{2} [\gamma_\mu, \gamma_\nu]$ being the antisymmetric tensor matrix. We note that the vector decay constants $f^\parallel_V$ are scale-independent quantities due to the vector current conservation protected by the Ward identity, and can therefore be directly measured, e.g, in the electromagnetic processes. In contrast, the tensor decay constants $f^\perp_V$ are scale-dependent, since the tensor current acquires a non-zero anomalous dimension under the renormalization group evolution (RGE). 

Its straightforward to define the decays constants of the flavor basis states $\vert n{\bar n} \rangle$ and $\vert s{\bar s} \rangle$ with the same momentum, polarizations and helicities, as $f_n^{\parallel}, f_n^{\perp}$ and $f_s^{\parallel}, f_s^{\perp}$, respectively. Following the mixing between the pseudoscalar mesons $\eta$-$\eta^\prime$ \cite{Feldmann:1998sh}, the relations between the decay constants of the vector mesons and the flavor basis read 
\beq \left( \begin{array}{c c} 
m_\omega f_\omega^{\parallel,q} & 
m_\omega f_\omega^{\parallel,s} \\
m_\phi f_\phi^{\parallel,q} & 
m_\phi f_\phi^{\parallel,s} \end{array} \right) 
= U(\varphi) \left( \begin{array}{c c} 
m_{nn} f_n^\parallel & 0 \\ 
0 & m_{ss} f_s^\parallel \end{array} \right), \quad \left( \begin{array}{c c} 
f_\omega^{\perp,n} & f_\omega^{\perp,s} \\
f_\phi^{\perp,n} & f_\phi^{\perp,s} \end{array} \right) = U(\varphi) \left( \begin{array}{c c} 
f_n^\perp & 0 \\ 0 & f_s^\perp \end{array} \right). \label{eq:mixing-decaycons}\eeq
Here, $m_\omega,m_\phi$ are the meson masses, and $m_{nn}^2, m_{ss}^2$ are the diagonal elements of the mass-squared matrix $U^{\mathsf T}(\varphi)\operatorname{diag}(m_\omega^2,m_\phi^2)U(\varphi)$, 
which is solved as 
\beq m_{nn}^2= m_\omega^2+\sin^2\varphi\,(m_\phi^2-m_\omega^2),\quad m_{ss}^2= m_\phi^2-\sin^2\varphi\,(m_\phi^2-m_\omega^2). \label{eq:mass-flavor-basis} \eeq
For simplicity, we define $G_n^\parallel \equiv m_{nn}f_n^\parallel$, $G_s^\parallel \equiv m_{ss}f_s^\parallel$ and treat them as free parameters in the study. 

We close this section with the constraints of the mixing angle $\varphi$ and the mass-multiplied longitudinal decay constants $G_n^\parallel$ obtained from electromagnetic decays. Considering the fractional charges of the quarks, $Q_u = 2/3$, $Q_d=Q_s = -1/3$, the electromagnetic current can be decomposed in terms of the isovector current $J_\mu^{I=1} = (u \gamma_\mu {\bar u} - d \gamma_\mu {\bar d})/\sqrt{2}$ and the isoscalar currents $J_\mu^{I=0} = (u \gamma_\mu {\bar u} + d \gamma_\mu {\bar d})/\sqrt{2}, J_\mu^{s} = s \gamma_\mu {\bar s}$: 
\beq J_\mu^{\rm em} = \frac{1}{3\sqrt{2}} J_\mu^{I=0} - \frac{1}{3} J_\mu^{s} + \frac{1}{\sqrt{2}} J_\mu^{I=1}. \label{eq:emcurrent-decomp}\eeq
In the isospin limit, the component $J_\mu^{I=1}$ does not contribute to the matrix element 
\beq \langle 0 \vert J_\mu^{\rm em} \vert V(p, \lambda) \rangle= m_V f^{\rm em}_V \eta_\mu^{(\lambda)}. 
\label{eq:em-me}\eeq
Hence, the electromagnetic decay constants, multiplied by the meson masses, are written as 
\beq m_\omega f_\omega^{\rm em} = \frac{\cos \varphi}{3\sqrt{2}} G_n^\parallel + \frac{\sin\varphi}{3} G_s^\parallel, \quad 
m_\phi f_\phi^{\rm em} = \frac{\sin \varphi}{3\sqrt{2}} G_n^\parallel - \frac{\cos\varphi}{3} G_s^\parallel. \label{em-decaycons-mixing}\eeq
The electromagnetic decay width of vector mesons is proportional to the squared decay constants, 
\beq \Gamma(V \to e^+e^-) = \frac{4\pi \alpha_{\rm em}^2}{3m_V^3} \vert m_V f_V^{\rm em} \vert^2 \left( 1+ \frac{2m_e^2}{m_V^2} \right) \sqrt{1 - \frac{4m_e^2}{m_V^2}}, \label{eq:width-em-decay}\eeq
where $\alpha_{\mathrm{em}}$ is the fine-structure constant and $m_e$ denotes the electron mass. 

\section{The study of $D \to V l^+ \nu_l$ decay from LCSRs} \label{sec:semileptonic} 

\begin{figure}[t] \centering 
\includegraphics[width=0.9\textwidth]{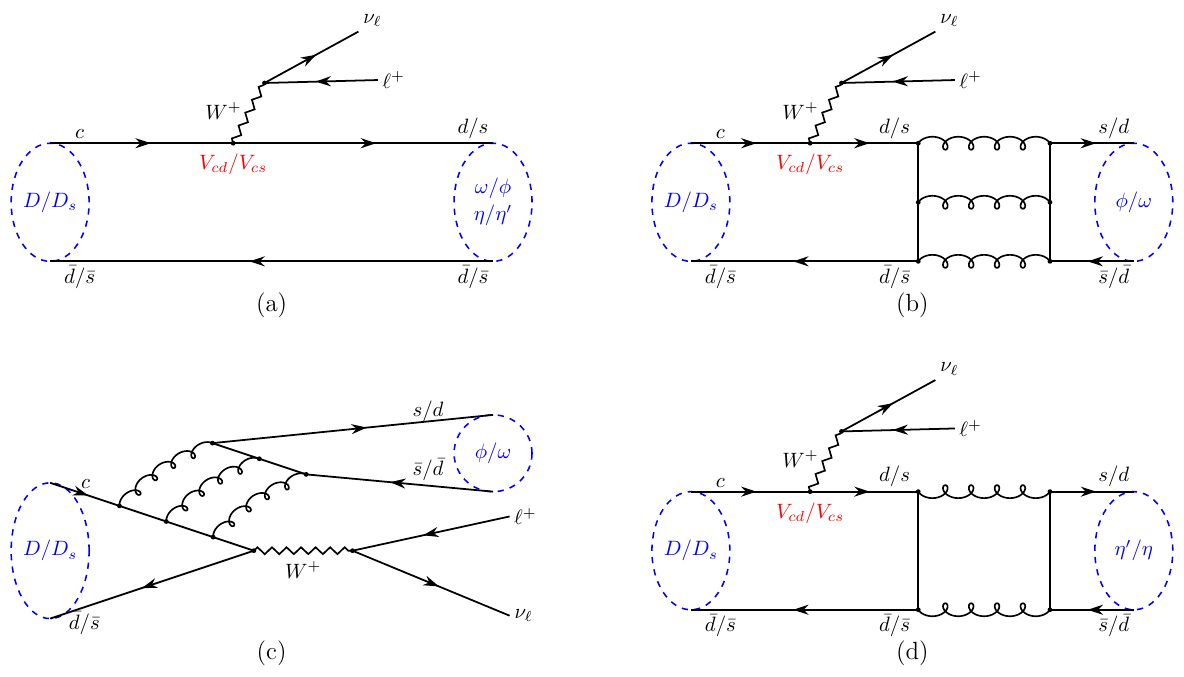} \vspace{-2mm}
\caption{Semileptonic charm decays proceeding via the flavor-favored transition at tree-level (a), the OZI-suppressed flavor-mixing mechanism (b, d), and the weak annihilation mechanism (c).} \label{fig:D2phi-omega} \end{figure}

Figure \ref{fig:D2phi-omega} depicts the leading diagrams contributing to the semileptonic charm decays $D_{(s)} \to \omega l^+ \nu_l$ and $D_{(s)} \to \phi l^+ \nu_l$. For comparison, the decays $D_{(s)} \to \eta l^+ \nu_l$ and $D_{(s)} \to \eta^\prime l^+ \nu_l$ are also presented. 
Diagram (a) shows the flavor-favored channels $D \to \omega l^+ \nu_l, D \to \eta l^+ \nu_l$ and $D_s \to \phi l^+ \nu_l, D_s \to \eta^\prime l^+ \nu_l$, which occur at tree level under $SU(3)$ flavor symmetry (and additionally under $U(1)_A$ anomaly for the pseudoscalar mesons $\eta, \eta^\prime$). Diagrams (b) and (d) show the OZI-suppressed decays $D \to \phi l^+ \nu_l, D_s \to \omega l^+ \nu_l$ and $D \to \eta^\prime l^+ \nu_l, D_s \to \eta l^+ \nu_l$, with vector and pseudoscalar mesons as the final state hadrons, respectively. Furthermore, diagram (c) illustrates one of the weak annihilation (WA) contributions to the OZI-suppressed decays $D \to \phi l^+ \nu_l$ and $D_s \to \omega l^+ \nu_l$. The remaining WA diagrams can be obtained by attaching the three-gluon vertices arbitrarily to the $c$-quark and light-antiquark lines of the initial $D_{(s)}$ meson. 

In perturbative QCD theory, the flavor transition $q{\bar q} \to q^\prime {\bar q}^\prime$, with $q$ and $q^\prime$ being different flavors, occurs via gluon exchange. It is clear that a single gluon state is not allowed due to color charge conservation. Moreover, the gluon field has a negative $C$-parity like the photon field. Hence, to form a color-neutral state $q^\prime {\bar q}^\prime$ with quantum number $1^{--}$, e.g., $\omega$ or $\phi$, three intermediate gluons are required at least. Meanwhile, two intermediate gluon fields can couple to the $0^{-+}$ state, such as $\eta$ and $\eta^\prime$. This observation naturally explains the small mixing angle between $\omega$ and $\phi$, in comparison to the mixing between $\eta$ and $\eta^\prime$. But keep in mind that this observation holds in the perturbative regime, where the strong coupling $\alpha_s$ is small. In $D_{(s)}$ decays, however, the typical charm mass is not large enough, so the mixing effect could be visible in the OZI-suppressed $D \to \phi l^+ \nu_l$ and $D_s \to \omega l^+ \nu_l$ decays. 

Concerning the WA mechanism, partly illustrated in figure (c), it is usually power-suppressed as ${\cal O}(\Lambda_{\rm QCD}/m_Q)$ in the heavy-quark limit, owing to the soft rearrangement or hard exchange between the light spectator quark in the heavy meson and the quarks produced in the WA interaction. Here $m_Q$ is the heavy quark mass. Nevertheless, the particular operators, such as the QCD penguin operators $O_5$ and $O_6$, can give rise to chiral enhancement effects that allow their annihilation contributions to evade the usual helicity suppression and become significant in $B \to \pi\pi, \pi K$ channels \cite{Chai:2022ptk}. The heavy quark expansion (HQE) is a tool that is barely usable in charm meson decays and requires caution, owing to the quark mass $m_c = 1.2-1.5$ GeV. In Ref. \cite{Gronau:2009mp}, Gronau and Rosner estimated a large WA contribution in the $D_s \to \omega l^+ \nu_l$ decay, raising the branching fraction to $(1.3 \pm 0.5) \times 10^{-3}$, an order of magnitude larger than the result obtained from the OZI-suppressed $\phi$-$\omega$ mixing and even about five percent of the flavor-favored channel ${\cal B}(D_s \to \phi l^+ \nu_l) = (2.36 \pm 0.26) \%$. This estimate rests mainly on two arguments. One is the differential analogy with semileptonic $B$-meson decays, and the other is the experimental inference of the WA contribution to the hadronic decay channel $D_s \to \omega \pi$. We first note that the convergence and systematic uncertainties of HQE in charm physics must be examined separately, and that the successful experience from $B$ physics cannot be directly transplanted. Second, the WA dynamics in hadronic decays cannot be directly transplanted to semileptonic decays either. Evidently, it is more complicated in hadronic decays. In addition, from the phenomenological side, one might expect a comparable WA contribution in the $D \to \eta l^+ \nu_l$ and $D \to \eta^\prime l^+ \nu_l$ decays, as in $D_s \to \omega l^+ \nu_l$. However, the $\eta$-$\eta^\prime$ mixing explains the branching fractions, at the level $10^{-3}$ and $10^{-4}$, respectively, very well \cite{Huang:2026hvs,BESIII:2025hjc,BESIII:2024njj}. 
In this work, we focus on the flavor-mixing mechanism in semileptonic decays. Our main purpose is to extract the $\phi$-$\omega$ mixing parameters from the available data and, conversely, to use the obtained result to predict the OZI-suppressed channels, such as $D,B \to \phi l^+ \nu_l$ and $D_s\to \omega l^+ \nu_l$. Further measurements would reveal whether the flavor-mixing or the WA mechanism dominates in these OZI-suppressed decays. 

In semileptonic beauty and charm decays, all QCD dynamics are encapsulated in the heavy-to-light transition form factors, which are defined through the matrix element of the weak quark current $\Gamma_\mu = {\bar q}_1 \gamma_\mu (1-\gamma_5) Q$ sandwiched between the on-shell heavy and light mesons. Taking the $D \to V$ transition as an example, the form factors are expressed as
\beq &&\langle V(p, \lambda) \vert \Gamma_\mu \vert D(P) \rangle = \frac{-{\cal O}^{V}_\mu \, V + {\cal O}^{A_2}_\mu \, A_2}{m_D+m_V} - \frac{{\cal O}^{A_1}_\mu}{m_D-m_V} \, A_1 + \frac{2m_V}{q^2} \, {\cal O}^{A_3}_\mu \, (A_3 - A_0), \non 
&& {\cal O}^{V}_\mu \equiv -2 \varepsilon_{\mu\nu\rho\sigma} \eta^{\ast \nu} q^\rho p^\sigma, \quad {\cal O}^{A_1}_\mu \equiv i \eta^{\ast}_\mu (m_D^2-m_V^2), \non 
&& {\cal O}^{A_2}_\mu \equiv i (P +p)_\mu (\eta^{\ast} \cdot q), \quad {\cal O}^{A_3}_\mu \equiv i q_\mu (\eta^{\ast} \cdot q). \label{eq:D2V-FF} \eeq 
Here, $p$ and $\eta$ denote the four-momentum and the polarization vector of the vector meson with helicity 
$\lambda$, respectively, and they satisfy the on-shell conditions $\eta^\ast \cdot p = 0$ and $p^2 = m_V^2$. 
$P$ is the four-momentum of the heavy meson, so that $q = P-p$ denotes the momentum transfer carried by the weak current. There are altogether four form factors, each a function of the momentum-transfer squared $q^2$. Among them, $V$ is the form factor associated with the vector current, while $A_0, A_1, A_2$ are the form factors corresponding to the axial-vector current. The auxiliary form factor $A_3 \equiv [(m_D +m_V) A_1 - (m_D - m_V) A_2]/(2m_V)$ is introduced to simplify the Lorentz decomposition of the matrix element, it coincides with the form factor associated with the longitudinally polarized axial-vector current, $A_3(0) = A_0(0)$, in the full recoiled limit. We adopt the Bjorken–Drell convention $\varepsilon_{0123} = 1$, with the Levi-Civita tensor normalized such that $\gamma_5 = i/4! \,  \varepsilon^{\mu\nu\rho\sigma} \gamma_\mu \gamma_\nu \gamma_\rho \gamma_\sigma$. 

To derive the $D \to V$ form factors, we start with the correlation function 
\beq  C[\Gamma_\mu] = i \int d^4x \,e^{i q \cdot x}
\langle V(p,\lambda)\vert {\rm T} \, \{ \Gamma_\mu(x),j_5(0) \} \vert 0 \rangle.
\label{eq:correlator} \eeq
It is a Fourier transformation of the matrix element with bilocal currents, says the weak current and the pseudoscalar current $j_5 = m_c {\bar c} i \gamma_5 q_2$, sandwiching between vacuum and the vector meson states. Here ${\rm T}$ indicates the time-ordering operator. The correlation function can be further decomposed according to Lorentz structure with specified polarization projections, as introduced in the form factor definition Eq. (\ref{eq:D2V-FF}):
\beq C[\Gamma_\mu] = C^V {\cal O}^V_\mu + C^{A_1} {\cal O}^{A_1}_\mu + C^{A_3} {\cal O}^{A_3}_\mu + C^{A_{23}} ({\cal O}^{A_2}_\mu - {\cal O}^{A_3}_\mu ). \label{eq:correlator-decomp} \eeq
Alternatively, it can be decomposed in terms of an orthogonal Lorentz basis $\{ p_{1 \mu}, p_{2 \mu}, p_{3 \mu}, p_{4 \mu} \}$: 
\beq && C[\Gamma_\mu] = C_1 p_{1 \mu} + C_2 p_{2 \mu} + C_3 p_{3 \mu} + C_4 p_{4 \mu}, \non 
&& p_{1 \mu} = {\cal O}_\mu^V, \quad 
p_{2 \mu} = {\cal O}_\mu^{A_1} - {\cal O}_\mu^{A_2}, \quad 
p_{3 \mu} = {\cal O}_\mu^{A_3} - \frac{q^2}{m_D^2 -m_V^2} {\cal O}_\mu^{A_2}, \quad 
p_{4 \mu} = {\cal O}_\mu^{A_3}. 
\label{eq:correlator-decomp-orth}\eeq
The invariant amplitudes or form factor densities constructed in these two bases are related via 
\beq && C_1 = C^V, \quad C_3 = - \frac{m_D^2-m_V^2}{q^2} (C^{A_{23}} + C^{A_1}), \non 
&& C_2 = C^{A_1}, \quad C_4 = C^{A_3} - C^{A_{23}} + \frac{m_D^2-m_V^2}{q^2} (C^{A_{23}} + C^{A_1}). 
\label{eq:IA-relations} \eeq  

The calculation of the correlation function (\ref{eq:correlator}) can proceed in two ways. When the intermediate $c$ quark is highly virtual, corresponding to the kinematical region $q^2 \ll m_c^2$ and $(p+q)^2 \ll m_c^2$, it propagates as 
\beq && S_c(x,0) \equiv - i \langle 0 \vert T \{ c_i(x) {\bar c}_j(0) \} \vert 0 \rangle 
= -\frac{i m_c^2}{4\pi^2} \left[ \frac{K_1 (m_c \sqrt{\vert x^2 \vert})}{\sqrt{\vert x^2 \vert}}
+\frac{i \slashed{x} K_2(m_c \sqrt{\vert x^2 \vert})}{\vert x^2 \vert} \right] \delta^{ij} \non
&& - \frac{i}{16\pi^2} \int_0^1 dv \,\Bigg[ m_c K_0(m_c \sqrt{\vert x^2 \vert})({\bf G} \cdot \sigma)^{ij}
+ \frac{i m_c K_1(m_c \sqrt{\vert x^2 \vert})}{\sqrt{ \vert x^2 \vert}}\big({\bar v} \slashed{x}({\bf G} \cdot \sigma) + v({\bf G} \cdot \sigma) \slashed{x} \big)^{ij} \Bigg]. \label{eq:propagator-c} \eeq 
Here, $\mathbf{G}^{\mu\nu}(vx) = g_s G^{\mu\nu a}(vx) \frac{\lambda^a}{2}$ is the field strength tensor, with $\lambda^a$ denoting the Gell-Mann color matrices and $v$ a dimensionless parameter that specifies the field's light-like spatial dependence. The function $K_i$ denotes the modified Bessel function of the second kind, and $D_{\mu}$ is the covariant derivative. The first and second terms in Eq. (\ref{eq:propagator-c}) correspond to the free charm-quark propagator and the leading quark-gluon interactions, respectively. Since the charm quark propagates almost freely, the light quark-antiquark pair is emitted with near lightlike separation, $x^2 \sim 0$, so that the vector meson can be described by LCDAs, which are collected in detail in Appendix \ref{app:LCDAs}. In semileptonic $D$ decays, the valid domain of the operator product expansion (OPE) for the correlation function near the light cone corresponds to $0 \leq q^2 \leq m_c^2 - 2m_c \chi$, here $\chi \sim 500$ MeV is a typical hadronic scale. At the quark-gluon level, the correlation function is cast into a twist-ordered convolution of LCDAs with hard coefficients. In this way, we extract the invariant amplitudes $C^V, C^{A_1}, C^{A_3}, C^{A_{23}}$, whose explicit expressions are collected in Appendix \ref{app:D2VFF-LCSRs}.

In parallel, when the momentum transfer squared and the interpolating virtuality both evolve into the physical region, $q^2 \sim (p+q)^2 \sim {\cal O}(m_c^2)$, $c$-flavored hadrons begin to form. In this kinematical region, the correlation function can be expressed as a dispersion relation in the variable $(p+q)^2$ at a fixed $q^2$. By virtue of the optical theorem, the imaginary part of the dispersion integral can further be written as a sum of possible contributions from all intermediate hadronic states with the appropriate quantum numbers. In our case, these are the $D$ meson and its excited states, together with the continuum spectrum. Isolating the contribution of the ground-state $D$ meson, we can express the correlation function as a product of the $D \to V$ transition form factors ($V, A_1,A_3,A_0$) and the decay constant of $D$ meson ($f_D$), with the introduction of a threshold parameter $s_0$. Implementing quark-hadron duality, the transition form factors are then expressed in terms of a convolution of vector-meson LCDAs and hard scattering amplitudes, ordered by twist.

To maintain good convergence of the twist expansion at the QCD level and to suppress the contributions from excited states and the continuum spectrum at the hadronic level, we subsequently apply the Borel transformation ${\hat {\rm B}}$ and ultimately obtain the LCSRs result for the $D \to V$ transition form factors: 
\beq F_i(q^2) = \kappa_i \frac{e^{m_D^2/M^2}}{m_D^2 f_D} \frac{m_c+m_{q_2}}{m_c} {\hat {\rm B}}[C_i], \quad F_{i=1,2,3,4} = \{ V, A_1, A_3, A_0 \}.  
\label{eq:B2VFF-LCSRs} \eeq
The kinematical prefactors are given by  
\beq \kappa_V = -(m_D + m_V), \quad 
\kappa_{A_0} = -\frac{q^2}{2m_V}, \quad 
\kappa_{A_1} = -(m_D - m_V), \quad 
\kappa_{A_3} = \frac{q^2}{2m_V}. 
\label{eq:D2VFF-LCSRs-prefactors}\eeq
The Borel transformation and the related integral functions can also be found in Appendix \ref{app:D2VFF-LCSRs}. For the semileptonic $B \to V l^+ \nu_l$ decays, the result can be obtained directly from Eq. (\ref{eq:D2V-FF}) by replacing the heavy-quark mass, the decay constant, and the LCSRs parameters ($s_0$ and $M^2$). 

The LCSRs predictions, owing to the convergence of the light-cone OPE, are reliable in the low-$q^2$ region, namely $0 \leq q^2 \lesssim 0.4$ GeV$^2$ for charm decays. The Bourrely–Caprini–Lellouch (BCL) parametrization \cite{Bourrely:2008za} is usually adopted to extend the LCSRs predictions across the entire $q^2$ range. This parametrization combines the nearest-pole dominance with a complex $z$-series expansion that exhibits good convergence of the truncated series up to $k=2$:
\beq && F_i(q^2) = P_i(q^2) \, \sum_{k=0}^{2} \alpha_k^i \left[ z(q^2)-z(0) \right]^k, \non 
&& P_i(q^2) = \frac{1}{1-q^2/m_{R,i}^2},\quad 
z(q^2) = \frac{\sqrt{t_+-q^2}-\sqrt{t_+-t_0}}{\sqrt{t_+-q^2}+\sqrt{t_+-t_0}}, \label{eq:BCL} \eeq
where $m_{R,i}$ denotes the resonance mass associated with the form factor $F_i$ and the $t$-variables read as $t_\pm = (m_D \pm m_V)^2$ and $t_0 = t_+ \left(1-\sqrt{1-\frac{t_-}{t_+} }\right)$. The expansion coefficients $\alpha_k^i$ are determined by fitting the parametrization to the LCSRs predictions, in particular, the zeroth-order expansion coefficient is identical to the corresponding form factor at the fully recoiled point, $\alpha_0^i=F_i(0)$. 

Multiplying the $D \to V$ transition matrix element with the polarization vector of the vector meson, we define the helicity amplitudes $H_i$, which are related to the form factors by 
\beq && H_t(q^2) = -\frac{2 i m_D \vert \vec{p} \vert}{\sqrt{q^2}} A_0(q^2),\quad 
H_\pm(q^2) = - i (m_D+m_V) A_1(q^2) \pm \frac{2 i m_D \vert \vec{p} \vert}{m_D+m_V} V(q^2), \non 
&& H_0(q^2) = - \frac{i (m_D+m_V)}{2m_V \sqrt{q^2}}(m_D^2-m_V^2-q^2) A_1(q^2) + \frac{2 i m_D^2 \vert \vec{p} \vert^2}{m_V (m_D+m_V) \sqrt{q^2}} A_2(q^2). \label{eq:helicity-amplitudes} \eeq
Here $\vec{p}$ represents the magnitude of the three-momentum of the vector meson. The differential decay width for $D \to V l^+ \nu_l$ decays is formally written in terms of these helicity amplitudes as 
\beq \frac{d \Gamma(D \to V l^+ \nu_l)}{dq^2} = \frac{G_F^2 \vert V_{c q_1} \vert^2 \, \vert \vec{p} \vert \, q^2 v_l^2}{96 \pi^3 m_D^2} \left[ (1+\delta_l) \sum_{i=+,-,0} \vert H_i(q^2) \vert^2 + 3\delta_l \vert H_t(q^2) \vert^2 \right]. \label{eq:diff-width} \eeq
For completeness, we write out the helicity-flip terms, which are proportional to the lepton mass squared through $\delta_l \equiv m_l^2/(2q^2)$. The velocity parameter is $v_l \equiv 1 - m_l^2/q^2$. Furthermore, the branching fraction is obtained by integrating the differential decay rates in Eq. (\ref{eq:diff-width}) over the entire kinematical range of momentum transfer squared, and multiplying the lifetime of $D$ meson 
\beq {\cal B}(D \to V l^+ \nu_l) = \tau_D \, \int_{m_l^2}^{(m_D-m_V)^2} \,d \Gamma(D \to V l^+ \nu_l). \label{eq:branching-fraction} \eeq
We do not distinguish the flavor components of the final vector mesons in Eq. (\ref{eq:diff-width}), hence, in the following discussion of $\phi$-$\omega$ mixing and $D_{(s)}, B \to V l^+\nu_l$ decays\footnote{We adopt the convention $V = \omega, \phi$ hereafter unless otherwise specified.}, an additional isospin factor $C_n = 1/\sqrt{2}$ should be multiplied by the obtained form factors associated with the light flavor basis $\vert u {\bar u} \rangle$ and $\vert d{\bar d} \rangle$. 

\section{Extraction of the $\phi$-$\omega$ mixing parameters} \label{sec:para-fit}

In this section, we attempt to extract the $\phi$-$\omega$ mixing parameters, including one mixing angle $\varphi$, two mass-multiplied longitudinal decay constants $G_n^\parallel, G_s^\parallel$ and two additional transverse decay constants $f_n^\perp, f_s^\perp$ at the default scale $\mu_0 = 1$ GeV. To this end, we first take into account the available data on the branching fractions of the $D \to \omega l^+ \nu_l$, $D_s \to \phi l^+ \nu_l$ and $B \to \omega l^+ \nu_l$ decays \cite{ParticleDataGroup:2026mpi}. Since these channels are all flavor-favored, their decay amplitudes are all proportional to $\cos\varphi$, and hence cannot disentangle the mixing angle from the decay constants. In order to achieve this disentanglement, we also consider the measurements of the electromagnetic decays $\omega \to e^+e^-$ and $\phi \to e^+e^-$ as inputs \cite{ParticleDataGroup:2026mpi}, whose decay amplitudes receive contributions from both the light and the strange flavors. In addition, we include the experimental upper limits, at the $90 \%$ confidence level, on the OZI-suppressed channels $D \to \phi e^+ \nu_e$ and $D_s \to \omega e^+ \nu_e$, which are sensitive to the small mixing angle and therefore provide a more stringent constraint on the parameter space. Table \ref{tab:fit-exp-inputs} lists all the data used in the extraction, together with the amplitude decomposition in terms of the different flavors. The upper and lower rows correspond to the electron channel and the muon channel, respectively.

\begin{table*}[t] \centering 
\caption{Experimental inputs used in the extraction.}
\label{tab:fit-exp-inputs} 
\setlength{\tabcolsep}{14pt} 
\renewcommand{\arraystretch}{1.3}
\begin{tabular}{l c c} \toprule
Observables & Data & Amplitude Decomposition\\ \midrule
$\mathcal{B}(D^+ \to \omega l^+\nu_l)$ \cite{ParticleDataGroup:2026mpi} & \makecell{$(1.69\pm0.11)\times10^{-3}$ \\ $(1.77\pm0.21)\times10^{-3}$} & $\cos \varphi \times$ [$D \to \phi^n$ Form factors] \\
$\mathcal{B}(D_s^+ \to \phi l^+ \nu_l)$ \cite{ParticleDataGroup:2026mpi} & \makecell{$(2.34\pm0.12)\times10^{-2}$ \\ $(2.24\pm0.11)\times10^{-2}$} & $\cos \varphi \times$ [$D_s \to \phi^s$ Form factors] \\
$\mathcal{B}(B^+ \to \omega l^+ \nu_l)$ \cite{ParticleDataGroup:2026mpi} & $(1.19\pm0.09)\times10^{-4}$ & $\cos \varphi \times$ [$B \to \phi^n$ Form factors] \\
$\Gamma(\omega\to e^+e^-)$ \cite{ParticleDataGroup:2026mpi} & $(0.643 \pm 0.019)\,\mathrm{keV}$ & $\frac{\cos\varphi}{3\sqrt{2}} G_n^\parallel + \frac{\sin\varphi}{3} G_s^\parallel$ \\
$\Gamma(\phi\to e^+e^-)$ \cite{ParticleDataGroup:2026mpi} & $(1.259 \pm 0.015) \,\mathrm{keV}$ & $\frac{\sin\varphi}{3\sqrt{2}} G_n^\parallel - \frac{\cos\varphi}{3} G_s^\parallel$ \\
\midrule
$\mathcal{B}(D^+\to\phi e^+\nu_e)$ \cite{BESIII:2015kin} & $<1.3\times10^{-5}$ & $\sin \varphi \times$ [$D \to \phi^n$ Form factors]\\
$\mathcal{B}(D_s^+\to\omega e^+\nu_e)$ \cite{CLEO:2011gyw} & $<2.0\times10^{-3}$ & $-\sin \varphi \times$ [$D_s \to \phi^s$ Form factors]\\
\bottomrule \end{tabular} \end{table*}

\begin{table*}[t] \centering 
\caption{Fundamental parameters taken from PDG.}
\label{tab:para-PDG} 
\setlength{\tabcolsep}{10pt} 
\renewcommand{\arraystretch}{1.3}
\begin{tabular}{c c c c } \toprule
$m_\omega=0.783$ GeV & $m_\phi=1.02$ GeV & 
$m_{D^+}=1.87$ GeV & $m_{D_s^+}=1.97$ GeV \\
$m_{B^+} = 5.28$ GeV & $f_{D^+} = 0.212$ GeV & 
$f_{D_s^+} = 0.251$ GeV \cite{BESIII:2021bdp} & $f_{B^+} = 0.190$ GeV \\
$\tau_{D^+} = 1.03$ ps & $\tau_{D_s} = 0.501$ ps & 
$\tau_{B^+} = 1.64$ ps & $G_F = 1.17 \times 10^{-5}$ GeV$^{-2}$ \\
$m_u = 2.16$ MeV & $m_d = 4.70$ MeV & $m_s = 93.5$ MeV & $m_c = 1.27$ GeV \\ 
$m_b = 4.18$ GeV & $m_e = 0.511$ MeV & $m_\mu = 0.106$ GeV & $\alpha^{-1}_{\rm em} = 137.0$ \\
$\vert V_{cd} \vert = 0.225$ & $\vert V_{cs} \vert = 0.973$ & $\vert V_{ub} \vert = 3.76 \times 10^{-3}$ & 
$\hbar=6.58 \times 10^{-13}$ GeV$\cdot$ps \\
$m_{D^+,1} = 2.01$ GeV & $m_{D^+, 2} = 2.43$ GeV & $m_{D^+,3} = 2.43$ GeV & $m_{D^+, 4} = 1.87$ GeV \\
$m_{D_s^+,1} = 2.12$ GeV & $m_{D_s^+, 2} = 2.46$ GeV & $m_{D_s^+,3} = 2.46$ GeV & $m_{D_s^+, 4} = 1.97$ GeV \\
$m_{B^+,1} = 5.32$ GeV & $m_{B^+, 2} = 5.73$ GeV & $m_{B^+,3} = 5.73$ GeV & $m_{B^+, 4} = 5.28$ GeV \\
\bottomrule \end{tabular} \end{table*}

From the theoretical side, the LCSRs calculation of heavy-to-light transitions involves the fundamental parameters of the hadrons and quarks involved, the nonperturbative LCDAs of the flavor states $\phi^n, \phi^s$, as well as the LCSRs parameters ($s_0$ and $M^2$) for each channel.  In Table \ref{tab:para-PDG}, we list all the fundamental parameters that can be found directly in the handbook of the Particle Data Group (PDG) \cite{ParticleDataGroup:2026mpi} or the Heavy Flavor Averaging Group (HFAG) \cite{FlavourLatticeAveragingGroupFLAG:2024oxs}. The quark masses are taken in the $\overline{\mathrm{MS}}$ scheme. For the light quark masses, $m_{u}, m_d$ and $m_s$, the default scale is set to $2$ GeV, whereas for the heavy quark masses, $m_c$ and $m_b$, the renormalization scale is chosen near the respective quark mass. 

\begin{table}[t] \centering 
\caption{Parameters in LCDAs of $\phi^n$ and $\phi^s$ states.} \label{tab:para-LCDAs} 
\setlength{\tabcolsep}{5pt} 
\renewcommand{\arraystretch}{1.3}
\begin{tabular}{cccccccccc} \toprule
States & \(a_2^\parallel\) \cite{Arthur:2010xf} & \(a_2^\perp\) \cite{Arthur:2010xf} & \(\zeta_3^\parallel\) \cite{Ball:2007rt} & \(\omega_3^\parallel\) \cite{Ball:2007rt} & \(\widetilde\omega_3^\parallel\) \cite{Ball:2007rt} & \(\omega_3^\perp\) \cite{Ball:2007rt} & \(\zeta_4\) \cite{Wu:2006rd} & \(\zeta_4^T\)  \cite{Wu:2006rd} &  \(\widetilde\zeta_4^T\) \cite{Wu:2006rd} \\ \midrule
$\phi^n$ & 0.15(12) & 0.14(12) & 0.030(10) & 0.15(5) & \(-0.090(30)\) & 0.55(25) & 0.15(5) & 0.10(5) & \(-0.10(5)\)\\
$\phi^s$ & 0.23(8) & 0.14(7) & 0.024(8) & 0.09(3) & \(-0.045(15)\) & 0.20(8) & 0.15(5) & 0.10(5) & \(-0.10(5)\)\\  \bottomrule \end{tabular} \end{table}

Table \ref{tab:para-LCDAs} lists the parameters entering the LCDAs of the flavor-distinguished $\phi^n$ and $\phi^s$ states, which are approximated by the distribution amplitudes of the $\omega$ and $\phi$ mesons, respectively. This is justified because the mixing effect has already been accounted for through the mixing angle and the flavor-distinguished decay constants. 
We take the leading-twist parameters, namely the second Gegenbauer coefficients $a_2^\parallel$ and $a_2^\perp$, from a combined determination based on lattice QCD and QCD sum rules \cite{Arthur:2010xf,Bharucha:2015bzk}. The nonperturbative parameters in the twist-three and twist-four LCDAs are taken from Ref. \cite{Ball:2007rt} and Ref. \cite{Wu:2006rd}, respectively. In addition, the relations between the twist-three parameters entering the two-particle and three-particle states, $\omega_3^\parallel = \frac{3}{2} \zeta_3^\parallel \omega_3^V$, $\widetilde{\omega}_3^\parallel = \zeta_3^\parallel \omega_3^A$, and $\omega_3^\perp = \frac{3}{2} \zeta_3^\parallel \omega_3^T$, are taken into account. Note that, for the scale-dependent LCDAs parameters, the default renormalization scale is again taken to be $1$ GeV. They are evolved to the characteristic energy scales $\mu = 1.4, 1.5$ and $2.2$ GeV for the semileptonic $D, D_s$ and $B$ decays, respectively. The LCSRs parameters are, in general, process dependent. The rule of thumb for choosing the threshold value $s_0$ and the Borel mass $M^2$,  as well as the underlying QCD understanding, can be found in our previous paper \cite{Lin:2025cmn}. In Table \ref{tab:para-LCSRs}, we present the values adopted in our study of the semileptonic decays $D_{(s)}, B \to \omega, \phi$ transitions. Of course, the variation of their values accounts for the systematic errors of the approach. 

\begin{table}[t] \centering 
\caption{LCSRs parameters in $D_{(s)}, B \to \omega, \phi$ transitions.} \label{tab:para-LCSRs} 
\setlength{\tabcolsep}{8pt} 
\renewcommand{\arraystretch}{1.3}
\begin{tabular}{c | c c c c } \toprule
Parameters & $D^+_{(s)} \to \omega (\phi)$ & $B^+ \to \omega$ & $D^+_{(s)} \to \phi (\omega)$ & $B^+ \to \phi$ \\
$s_0$ (GeV$^2$) & $7.6 \pm 0.8$ & $36.0 \pm 2.0$ & $7.6 \pm 0.8$ & $36.0 \pm 2.0$ \\ 
$M^2$ (GeV$^2$) & $4.3 \pm 1.0$ & $12.0 \pm 2.4$ & $4.3 \pm 1.0$ & $12.0 \pm 2.4$ \\ \bottomrule \end{tabular} \end{table}

We can now extract the mixing parameters $\boldsymbol{\theta} = \{ \varphi, G_n^\parallel, G_s^\parallel, f_n^\perp, f_s^\perp \}$ by fitting the LCSR calculations of the branching fractions (${\cal B}$) and decay widths ($\Gamma$) to the measurements, as listed in Table \ref{tab:fit-exp-inputs}. As before, we take the default scale of $1$ GeV for the transverse decay constants $f_n^\perp$ and $f_s^\perp$. In addition, we constrain the four decay constants to be nonnegative and allow the mixing angle to vary over the broad range $-45^\circ \leq \varphi \leq 45^\circ$. All other inputs, such as the nonperturbative parameters in the LCDAs listed in Table \ref{tab:para-LCDAs} as well as the LCSRs parameters presented in Table \ref{tab:para-LCSRs} are fixed at their central values. 

We define the following fit statistic, 
\beq  \chi_{\rm tot}^2(\boldsymbol{\theta})=\sum_{i=1}^{7}\frac{\bigl[O_i^{\rm th}(\boldsymbol{\theta})-O_i^{\rm exp}\bigr]^2}{\sigma_i^2}-2\ln\frac{\mathcal{L}_{\rm BESIII}(S_{\rm BESIII})}{\mathcal{L}_{\rm BESIII}(0)}-2\ln\frac{\mathcal{L}_{\rm CLEO}(S_{\rm CLEO})}{\mathcal{L}_{\rm CLEO}(0)}
\label{eq:chi-total} \eeq
assuming no correlation between the different measurements. In this definition, the sum runs over the five semileptonic branching fractions (${\cal B}$) and the two electromagnetic decay widths ($\Gamma$). For each observable, $O_i^{\rm th}(\boldsymbol{\theta})$ is the theoretical prediction and $O_i^{\rm exp}$ is the experimental central value, with $O$ being ${\cal B}$ and $\Gamma$, while $\sigma_i$ denotes its experimental uncertainty. The last two logarithmic terms encode the constraints from the OZI-suppressed channels $D \to \phi e^+ \nu_e$ and $D_s \to \omega e^+ \nu_e$, where $S_{\rm BESIII} \simeq 136376\,\mathcal{B}^{\rm th}(D^+\to\phi e^+\nu_e)$ and $S_{\rm CLEO} \simeq 1862 \, \mathcal{B}^{\rm th}(D_s^+\to\omega e^+\nu_e)$ are the expected signal yields, estimated by accounting for the tag yields and the signal efficiencies reported in Refs.~\cite{BESIII:2015kin,CLEO:2011gyw}. We model the two candidate events of $D \to \phi l^+\nu_l$ decay observed in the signal region \cite{BESIII:2015kin} by a Poisson distribution with mean $b + k S_{\rm BESIII}$. Here $b$ and $k$ denote the expected background and the multiplicative signal normalization factor, respectively, and we impose the Gaussian constraints $b = 4.20 \pm 1.50$ and $k = 1.00 \pm 0.05$. We then maximize the likelihood over these two nuisance parameters at each $S_{\rm BESIII}$ to reconstruct the approximate likelihoods, normalized to the likelihood at zero signal. 
For the $D_s \to \omega l^+ \nu_l$ decay, we digitize the statistical likelihood
depicted in figure 7 of Ref. \cite{CLEO:2011gyw} and fold in the background, lineshape, and normalization uncertainties from table VI there to obtain $\mathcal L_{\rm CLEO}$. 

Minimizing $\chi_{\rm tot}^2 (\boldsymbol{\theta})$, we obtain the best-fit parameters. To determine the interval for $\varphi$, the parameter most sensitive to $\phi$-$\omega$ mixing, we fix it and minimize over the remaining four parameters, $\boldsymbol{\beta}=\{ G_n^\parallel, G_s^\parallel, f_n^\perp(\mu_0), f_s^\perp(\mu_0) \}$, by constructing the profile statistic 
\beq \Delta \chi_{\rm prof}^2(\varphi) = \min_{\boldsymbol{\beta}} \chi_{\rm tot}^2 (\boldsymbol{\beta},\varphi) - 
\min_{\boldsymbol{\theta}} \chi_{\rm tot}^2(\boldsymbol{\theta}). \label{eq:chi-profile} \eeq
In the asymptotic one-parameter likelihood-ratio approximation, the values of $\varphi$ satisfying $\Delta\chi_{\rm prof}^2(\varphi)\leq1$ form the nominal $68.3\%$ confidence region. For each component of $\boldsymbol{\beta}$, the corresponding one-parameter interval is obtained by finding its minimum and maximum over all points satisfying $\chi_{\rm tot}^2(\boldsymbol{\theta})-\chi_{\rm tot,min}^2\leq1$. These intervals reflect the experimental uncertainties with the LCSRs inputs held fixed. 

\begin{figure}[t] \centering
\includegraphics[width=0.6\linewidth]{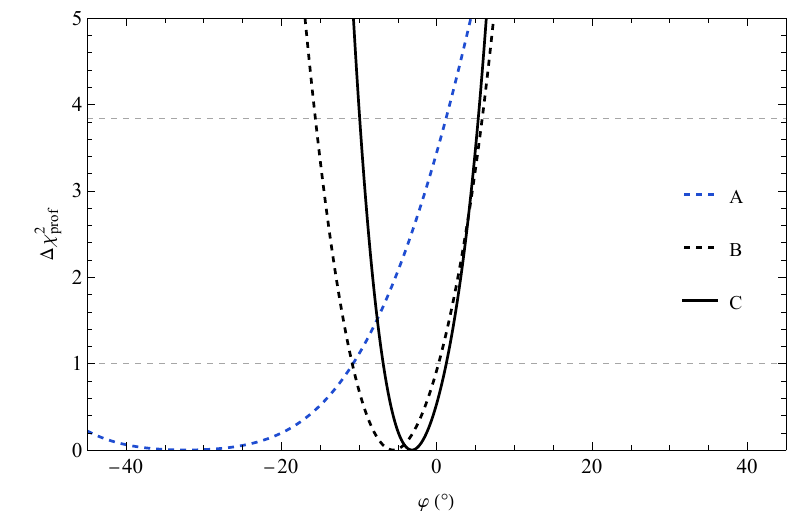} \vspace{-2mm}
\caption{Profile $\Delta\chi^2$ as a function of the $\phi$-$\omega$ mixing angle $\varphi$. The horizontal dashed lines at $\Delta\chi_{\rm prof}^2=1$ and $3.841$ mark the nominal $68.3\%$ and $95\%$ confidence levels.}
\label{fig:DeltaChi2} \end{figure}

In Fig. \ref{fig:DeltaChi2}, we present the constraints on the mixing angle obtained from Eq. (\ref{eq:chi-profile}). Curve A shows the result using only the seven experimental data points, curve B includes the upper limit on the branching fraction for $D^+\to\phi e^+\nu_e$ from BESIII, and curve C further adds the upper limit on $D_s^+\to\omega e^+\nu_e$ from CLEO. For each curve, we profile over the $\boldsymbol{\beta}$ parameters and subtract the minimum $\chi^2$ of that fit. Curve A yields a broad interval for the mixing angle, $[-45.0^\circ, -10.7^\circ]$, with the minimum at $-32.27^\circ$. Including the branching fraction upper limit of the OZI-suppressed $D^+ \to \phi e^+ \nu_e$ decay shifts the fit minimum to $-5.56^\circ$ and gives a much narrower interval, $[-10.85^\circ, 0.27^\circ]$ is arrived. Further including the $D_s \to \omega e^+ \nu_e$ constraint shifts the $\triangle \chi^2_{\rm prof}$ curve slightly to the right along the mixing-angle axis. The significant improvement in the fit obtained by including the OZI-suppressed constraints is naturally attributed to the sensitivity of the mixing angle in terms of $\sin^2 \varphi$. 

\begin{table}[tb] \centering
\caption{$\phi$-$\omega$ mixing parameters extracted from the fit C.} 
\label{tab:profile-results}
\setlength{\tabcolsep}{8pt}
\renewcommand{\arraystretch}{1.3}
\begin{tabular}{@{}ccccc@{}} \toprule
$G_n^\parallel$ ($\mathrm{GeV}^2$) & $f_n^\perp(\mu_0)$ ($\mathrm{GeV}$) & $G_s^\parallel$ ($\mathrm{GeV}^2$) & $f_s^\perp(\mu_0)$ ($\mathrm{GeV}$) & $\varphi$ (Degree) \\ \midrule
$0.176^{+0.020}_{-0.025}$ & $0.160^{+0.018}_{-0.014}$ & $0.225^{+0.009}_{-0.009}$ & $0.233^{+0.007}_{-0.007}$ & $-3.17^{+4.43}_{-3.69}$ \\
\bottomrule \end{tabular} \end{table}

\begin{table}[tb] \centering
\caption{The comparison of $\phi$-$\omega$ mixing angle extracted from different approaches.} \label{tab:mixing-angle}
\setlength{\tabcolsep}{8pt}
\renewcommand{\arraystretch}{1.2}
\begin{tabular}{@{}cccccc@{}} \toprule
Approach & This work & HLM \cite{Huang:2021kfm} & NJL \cite{Volkov:2020jor} & $\chi$PT \cite{Kucukarslan:2006wk} & $VP\gamma$ coupling \cite{Escribano:2007cd,Ambrosino:2009sc} \\ 
Data & \makecell{$D_{(s)}, B \to V l^+ \nu_l$ \\ $V \to e^+e^-$} & $\chi_{cJ} \to \phi\phi$ & $\phi \to \pi^0 \gamma$ & $V \to \pi^+\pi^-$ & \makecell{ $V \to P \gamma$ \\ $P \to V \gamma$}  \\ \midrule
$\varphi$ (Degree) & $-3.17^{+4.43}_{-3.69}$ & $\sim - 3.7$ & $\pm 3.1 \pm 0.3$ & $-3.4 \pm 0.3$ & $3.32 \pm 0.09$ \\
\bottomrule \end{tabular} \end{table}

We present in table \ref{tab:profile-results} the extraction of the $\phi$-$\omega$ mixing parameter from fit C. Our result for the mixing angle is $\varphi = - 3.17^{+4.43}_{-3.69}$ Degree. In Table \ref{tab:mixing-angle}, we compare it with results obtained from other approaches and the corresponding data used in these extractions, such as the hadronic loop mechanism (HLM) \cite{Huang:2021kfm}, the Nambu–Jona-Lasinio (NJL) model \cite{Volkov:2020jor}, chiral perturbation theory ($\chi$PT) \cite{Kucukarslan:2006wk}, and the $VP\gamma$ effective coupling model \cite{Escribano:2007cd,Ambrosino:2009sc}.
For a convenient comparison, we have unified the definition of the $\phi$-$\omega$ mixing in the $\chi$PT determination, $\vert \omega \rangle = \cos\varphi \vert \phi_n \rangle + \sin \varphi \phi_s \rangle$, to our convention $\vert \omega \rangle = \cos\varphi \vert \phi_n \rangle - \sin \varphi \phi_s \rangle$ defined in Eq. (\ref{eq:phi-omega-mixing}). In addition, the NJL analysis gives $ \vert \varphi \vert=(3.1\pm0.3)^\circ$ from $\phi\to\pi^0\gamma$, whose width is proportional to $\sin^2\varphi$ and therefore leaves the sign undetermined. Since there is no precise data on the OZI-suppressed decays $D \to \phi e^+ \nu_e$ and $D_s \to \omega e^+ \nu_e$, our determination of the mixing angle $\varphi$ still carries sizable uncertainty compared with the determinations from other approaches, even though the central values are very close to each other. For the decay constants $\boldsymbol{\beta}$, on the other hand, we achieve good accuracy. This is because these four parameters interact collinearly in the amplitudes of $D_{(s)}, B \to V l^+ \nu_l$ and $V \to e^+e^-$ decays. We note that the result shown in Table \ref{tab:profile-results} does not account for the systematic uncertainty associated with the LCSRs approach. We estimate it by varying the LCSRs parameters within the chosen region listed in Table \ref{tab:para-LCSRs}, and find an additional uncertainty of $\pm 1.2$ Degree for the mixing angle $\varphi$. 

\section{$\phi$-$\omega$ mixing effect in the semileptonic $D_{(s)}$ and $B$ decays} \label{sec:pheno}

\begin{figure}[t] \centering 
\includegraphics[width=0.8\linewidth]{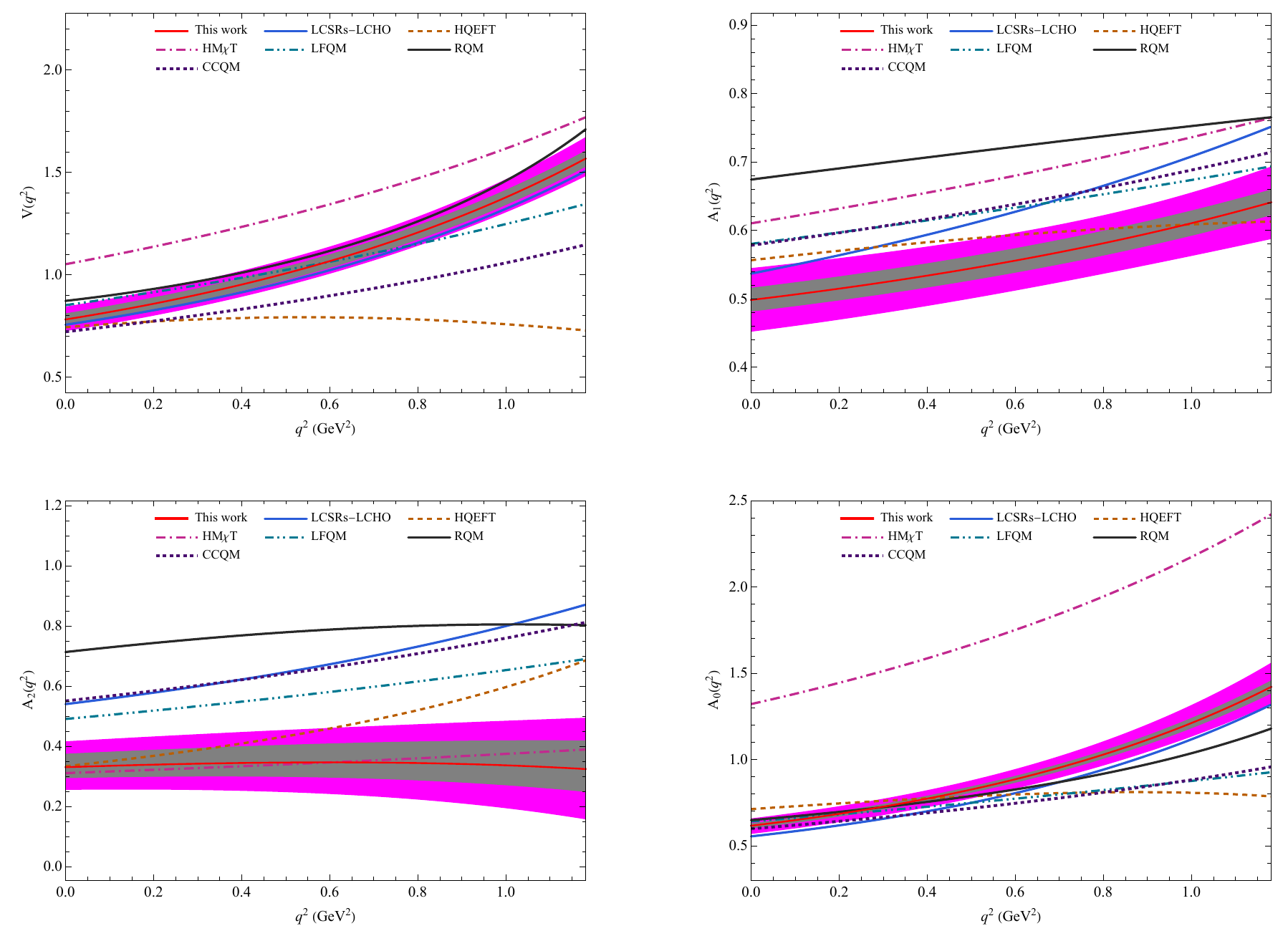} \vspace{-2mm} 
\caption{$D^+ \to \omega$ form factors obtained in our analysis, in comparing with other calculations.} \label{fig:DpOmegaFFs} \vspace{-4mm} \end{figure}

\begin{figure}[t] \centering
\includegraphics[width=0.8\linewidth]{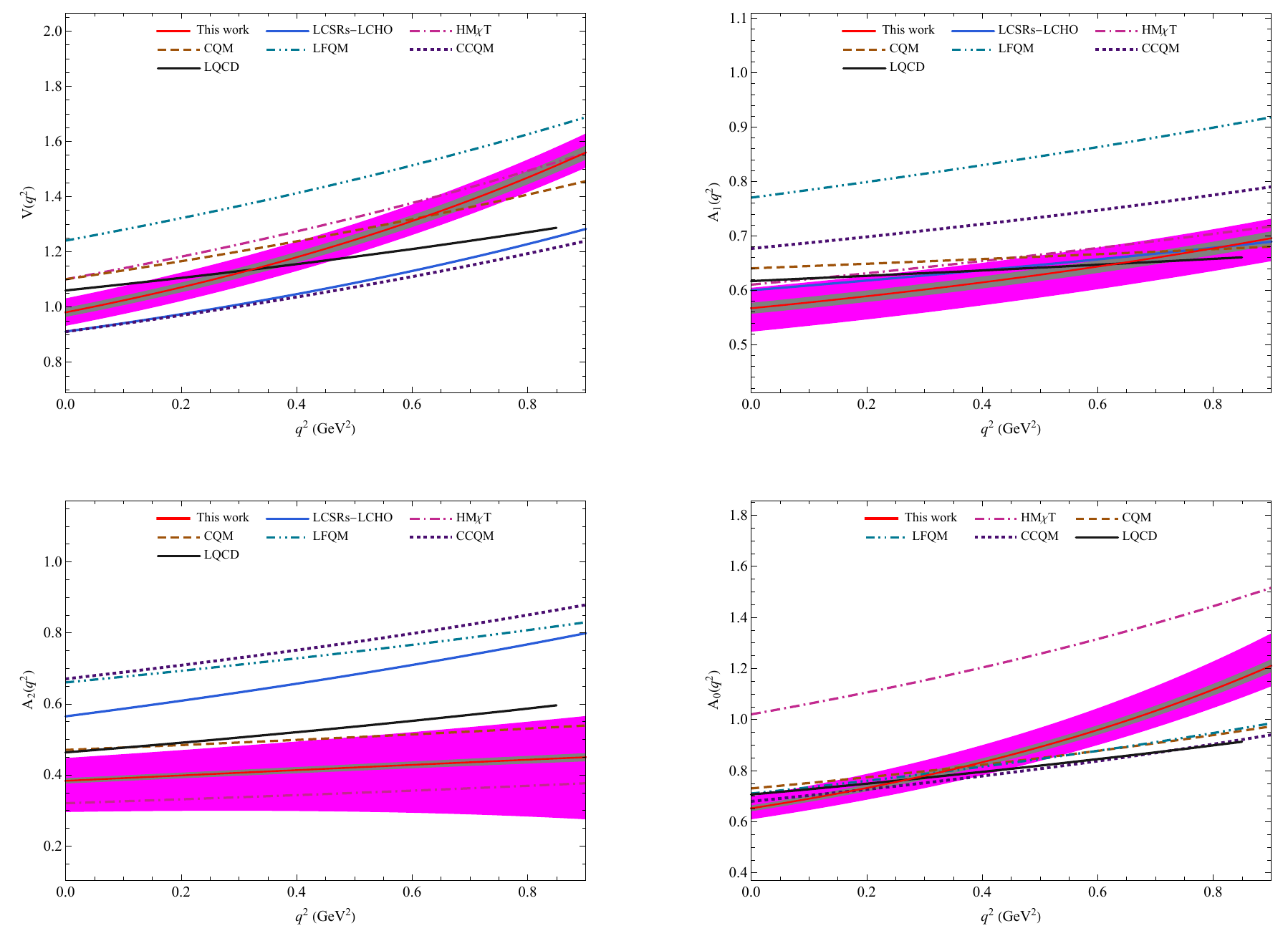} \vspace{-2mm} 
\caption{The same as figure \ref{fig:DpOmegaFFs}, but for $D_s^+ \to \phi$ transition.}
\label{fig:DsPhiFFs} \vspace{-4mm} \end{figure}

\begin{figure}[t] \centering
\includegraphics[width=0.8\linewidth]{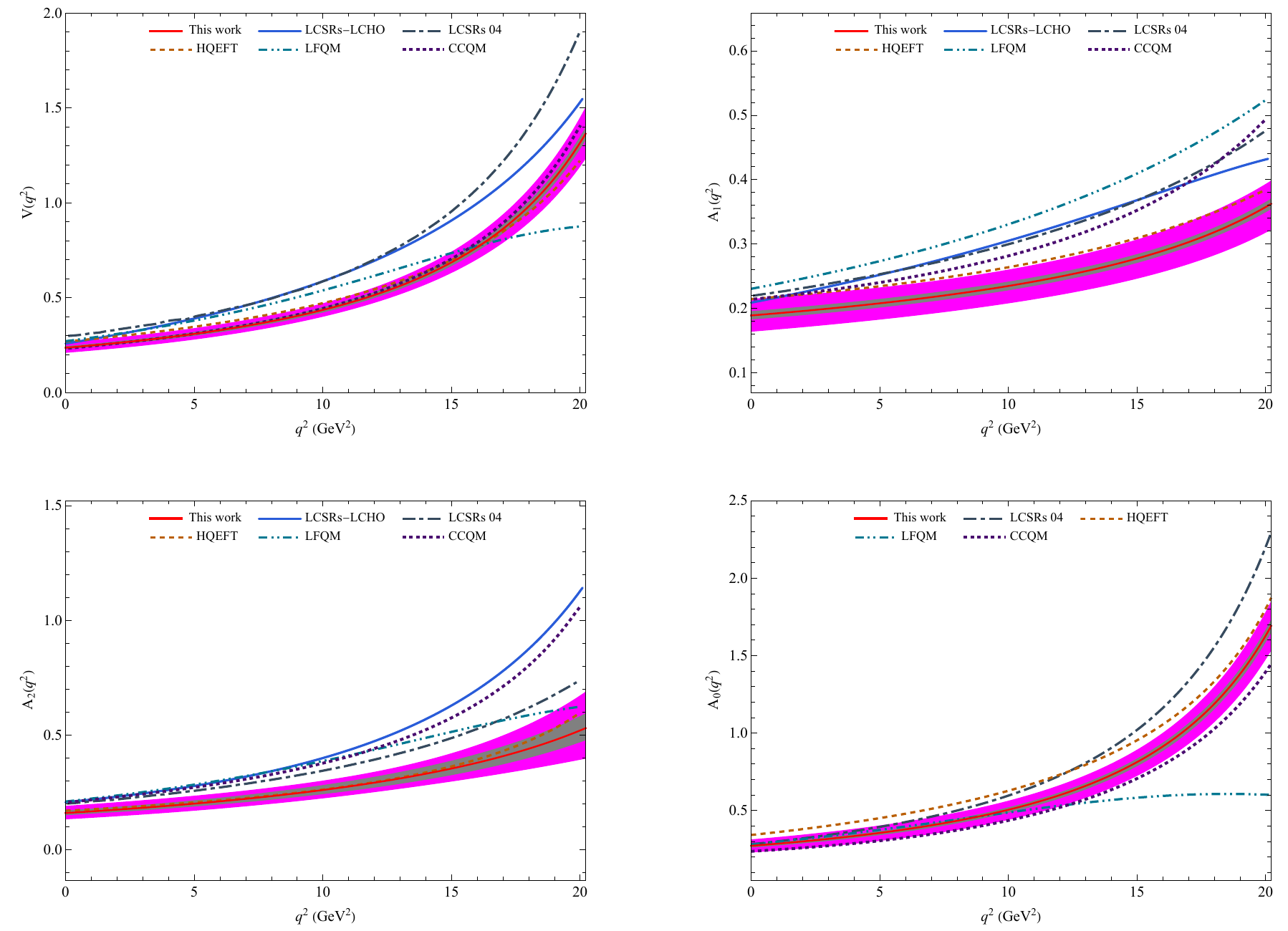} \vspace{-2mm} 
\caption{The same as figure \ref{fig:DpOmegaFFs}, but for $B \to \omega$ transition.}
\label{fig:BpOmegaFFs}  \vspace{-4mm} \end{figure}

With the obtained $\phi$-$\omega$ mixing parameters, we now discuss the mixing effects in the semileptonic decays of charm and beauty mesons with an isoscalar vector meson in the final state, namely $D_{(s)} \to V l^+ \nu_l$ and $B \to V l^+ \nu_l$. The LCSRs predictions for the flavor-favored $D \to \omega$, $D_s \to \phi$ and $B \to \omega$ transition form factors, together with the $z$-series extrapolations to the full kinematical regions using the BCL parameters listed in Table \ref{tab:BCLparameters}, are presented in Figures \ref{fig:DpOmegaFFs}, \ref{fig:DsPhiFFs}, and \ref{fig:BpOmegaFFs}, respectively\footnote{As noted after Eq. (\ref{eq:branching-fraction}), the curves for the $D, B \to \omega$ transition form factors shown in Figs. \ref{fig:DpOmegaFFs} and \ref{fig:BpOmegaFFs}, as well as the $D, B \to V$ form factors listed in Table \ref{tab:BCLparameters}, include an additional factor of $\sqrt{2}$ relative to the original form factors. This factor is introduced to facilitate comparison with other results.}. We also present in the lower panel of Table \ref{tab:BCLparameters} the BCL parameters for the OZI-suppressed transitions $D \to \phi, D_s \to \omega$ and $B \to \phi$. 

\begin{table*}[b] \centering
\caption{The BCL parameters in Eq.~(\ref{eq:BCL}), obtained by matching to our LCSRs predictions. The pole masses of the lowest-lying excited states are listed in Table~\ref{tab:para-PDG}.} \label{tab:BCLparameters} \small
\setlength{\tabcolsep}{6pt}
\renewcommand{\arraystretch}{1.2}
\begin{tabular}{c c | ccc | ccc | ccc} \hline
\multirow{2}*{$F_i(q^2)$} & \multirow{2}*{$J^P$} & 
\multicolumn{3}{c}{$D \to \omega$} & \multicolumn{3}{c}{$D_s \to \phi$} & 
\multicolumn{3}{c}{$B \to \omega$} \\ 
\cline{3-5}\cline{6-8}\cline{9-11}
& & $\alpha_0$ & $\alpha_1$ & $\alpha_2$ & $\alpha_0$ & $\alpha_1$ & $\alpha_2$ &
$\alpha_0$ & $\alpha_1$ & $\alpha_2$ \\ \hline
$V$ & $1^-$ & $0.780$ & $-4.328$ & $61.291$ & $0.980$ & $-6.931$ & $116.760$ & $0.236$ & $-0.444$ & $1.685$ \\
$A_1$ & $1^+$ & $0.498$ & $0.207$ & $11.356$ & $0.567$ & $-0.334$ & $23.237$ & $0.189$ & $0.374$ & $0.623$ \\
$A_2$ & $1^+$ & $0.330$ & $0.208$ & $-29.047$ & $0.383$ & $-0.441$ & $-17.181$ & $0.160$ & $-0.296$ & $-0.397$ \\
$A_0$ & $0^-$ & $0.615$ & $-3.571$ & $76.176$ & $0.652$ & $-6.602$ & $144.348$ & $0.271$ & $-0.451$ & $2.612$ \\
\hline\hline
\multirow{2}*{$F_i(q^2)$} & \multirow{2}*{$J^P$} & 
\multicolumn{3}{c}{$D \to \phi$} & \multicolumn{3}{c}{$D_s \to \omega$} & \multicolumn{3}{c}{$B \to \phi$} \\ 
\cline{3-5}\cline{6-8}\cline{9-11}
& & $\alpha_0$ & $\alpha_1$ & $\alpha_2$ & $\alpha_0$ & $\alpha_1$ & $\alpha_2$ &
$\alpha_0$ & $\alpha_1$ & $\alpha_2$ \\ \hline
$V$ & $1^-$ & $-0.043$ & $0.264$ & $-4.484$ & $0.054$ & $-0.347$ & $5.002$ & $-0.013$ & $0.024$ & $-0.102$ \\
$A_1$ & $1^+$ & $-0.026$ & $0.001$ & $-0.905$ & $0.033$ & $0.004$ & $0.869$ & $-0.010$ & $-0.022$ & $-0.038$ \\
$A_2$ & $1^+$ & $-0.011$ & $-0.104$ & $3.706$ & $0.031$ & $-0.126$ & $0.661$ & $-0.008$ & $0.013$ & $0.078$ \\
$A_0$ & $0^-$ & $-0.032$ & $0.269$ & $-6.714$ & $0.035$ & $-0.221$ & $3.974$ & $-0.014$ & $0.026$ & $-0.226$ \\
\bottomrule \bottomrule 
\end{tabular} \end{table*}

In the form factor plots shown in Figures \ref{fig:DpOmegaFFs}-\ref{fig:BpOmegaFFs}, the LCSRs predictions in the small-to-intermediate $q^2$ region ($0 \leq q^2 \leq 0.4$ GeV$^2$ for the $D \to \omega, D_s \to \phi$ transitions and $0 \leq q^2 \leq 12$ GeV$^2$ for the $B \to \omega$ transition), as well as the $z$-series extrapolations at large momentum transfers ($0.4 \leq q^2 \simeq 1.2$ GeV$^2$, $0.4 \leq q^2 \simeq 0.9$ GeV$^2$ and $12 \leq q^2 \simeq 20$ GeV$^2$ for $D$, $D_{s}$ and $B$ decays, respectively), are plotted as red curves. The uncertainties arising from the mixing parameters $\boldsymbol{\theta}$ are shown as gray bands. In addition, the uncertainties from the LCSRs parameters $M^2, S_0$ and the lowest-order Gegenbauer coefficients $a_2^\parallel, a_2^\perp$ are overlaid as magenta bands. 
It can be seen that, generally speaking, the LCSRs parameters are the predominant source of the theoretical uncertainties for these flavor-favored channels, while the influence of the mixing parameters is modest. For a visual comparison, we also show results obtained from other approaches, such as the LCSRs with the light-cone harmonic oscillator (LCSRs-LCHO) model used to describe hadron wave functions \cite{Yang:2025kyw,Wang:2025oix,Yang:2025gcm}, the previous LCSRs (LCSRs 04) \cite{Ball:2004rg}, heavy quark effective field theory (HQEFT) \cite{Wu:2006rd}, heavy meson chiral theory (HM$\chi$T) \cite{Fajfer:2005ug}, the light-front quark model (LFQM) \cite{Verma:2011yw,Chang:2019mmh}, the relativistic quark model (RQM) \cite{Faustov:2019mqr}, the constituent quark model (CQM) \cite{Melikhov:2000yu}, the covariant confined quark model (CCQM) \cite{Ivanov:2019nqd,Soni:2020bvu}, and lattice QCD (LQCD) \cite{Donald:2013pea}.

\begin{figure}[t] \centering
\includegraphics[width=0.9\linewidth]{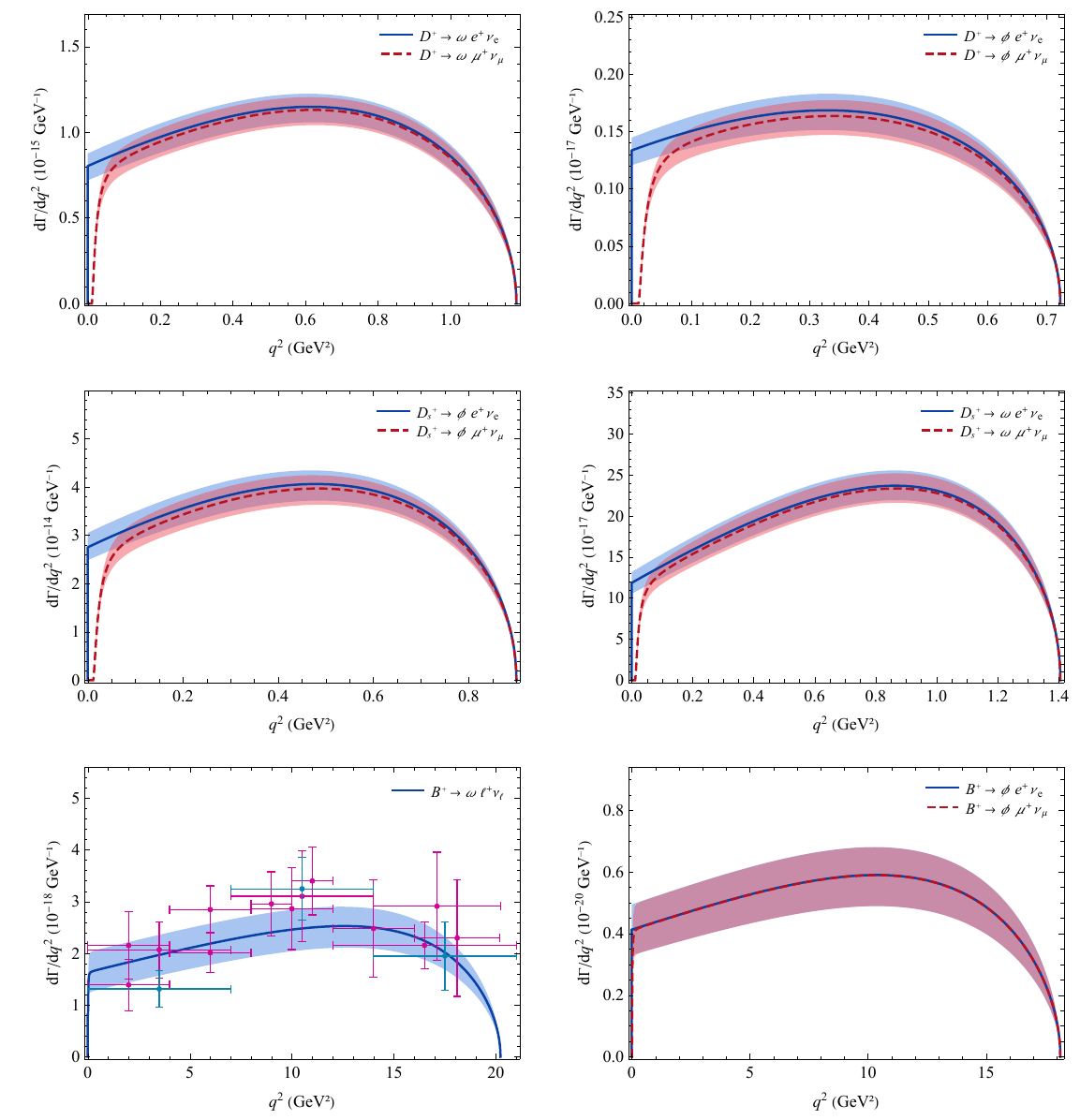} \vspace{-2mm}
\caption{Differential decay widths of $D_{(s)}, B \to V l^+ \nu_l$ ($V = \omega, \phi$ and $l = e, \mu$) decays.}
\label{fig:semileptonic-widths} \vspace{-4mm} \end{figure}

The form factors obtained above yield the LCSRs predictions for the differential decay widths, which are then converted into branching fractions after integrating over the momentum transfer squared $q^2$, for the semileptonic decays from Eqs. (\ref{eq:helicity-amplitudes}, \ref{eq:diff-width}). We present the differential decay widths for the  $D_{(s)}, B \to V l^+ \nu_l$ decays in Figure \ref{fig:semileptonic-widths}, where we show only the uncertainties from the LCSRs parameters, taking the mixing parameters at their central values. There are two reasons for this choice. First, the uncertainties for the flavor-favored channels mainly come from the LCSRs themselves as what we have seem from Figures (\ref{fig:DpOmegaFFs}-\ref{fig:BpOmegaFFs}). Second, for the OZI-suppressed channels, the apparent sensitivity to the mixing angle would yield very broad bands. In Figure \ref{fig:semileptonic-widths}, the left panels show the flavor-favored channels, and the right panels display the results for the OZI-suppressed channels. It is straightforward to see that the decay widths of the OZI-suppressed decays are two to three orders of magnitude smaller than those of the flavor-favored decays. In particular, data are available for the $B \to \omega l^+ \nu_l$ decay, where $l^+\nu_l$ denotes the electron–muon average, from BaBar \cite{BaBar:2013pls,BaBar:2012thb,BaBar:2012dvs} and Belle \cite{Belle:2013hlo} collaborations. These data are depicted for comparison in magenta and blue, respectively.

\begin{table*}[t] \centering
\caption{Branching fractions (${\cal B}$) of the semileptonic decays and partial widths ($\Gamma$) of the electromagnetic decays.}
\label{tab:br-width} \small
\setlength{\tabcolsep}{5pt}
\renewcommand{\arraystretch}{1.3}
\begin{tabular}{@{}lccccc@{}} \toprule
& \makecell{${\cal B}(D\to\omega e^+\nu_e)$ \\ $(\times 10^{-3})$} & \makecell{${\cal B}(D\to\omega\mu^+\nu_\mu)$ \\ $(\times 10^{-3})$} & \makecell{${\cal B}(D_s\to\phi e^+\nu_e)$ \\ $(\times 10^{-2})$}& \makecell{${\cal B}(D_s\to\phi \mu^+\nu_\mu)$ \\ $(\times 10^{-2})$}& \makecell{${\cal B}(B\to\omega l^+\nu_l)$ \\ $(\times 10^{-4})$} \\ \hline
No mixing & $1.48^{+0.10}_{-0.12}$ & $1.42^{+0.10}_{-0.12}$ & $1.81^{+0.13}_{-0.16}$ & $1.71^{+0.12}_{-0.15}$ & $0.87^{+0.14}_{-0.15}$ \\
Mixing & $1.80^{+0.12}_{-0.15}\,{}^{+0.09}_{-0.09}$ & $1.73^{+0.12}_{-0.14}\,{}^{+0.08}_{-0.08}$ & $2.35^{+0.17}_{-0.20}\,{}^{+0.08}_{-0.08}$ & $2.23^{+0.16}_{-0.19}\,{}^{+0.08}_{-0.08}$ & $1.06^{+0.17}_{-0.18}\,{}^{+0.05}_{-0.05}$ \\
PDG~\cite{ParticleDataGroup:2026mpi} & $1.69\pm0.11$ & $1.77\pm0.21$ & $2.34\pm0.12$ & $2.24\pm0.11$ & $1.19\pm0.09$ \\ \hline \hline
& \makecell{$\Gamma(\omega\to e^+e^-)$ \\ $(\mathrm{keV})$} & \makecell{$\Gamma(\phi\to e^+e^-)$ \\ $(\mathrm{keV})$} & \makecell{${\cal B}(D^+\to\phi e^+\nu_e)$ \\ $(\times 10^{-5})$} & \makecell{${\cal B}(D_s^+\to\omega e^+\nu_e)$ \\ $(\times 10^{-3})$} & \makecell{${\cal B}(B^+\to\phi l^+ \nu_l)$ \\ $(\times 10^{-6})$} \\ \hline
No mixing & $0.614^{+0.051}_{-0.049}$ & $1.320^{+0.046}_{-0.045}$ & -- & -- & --\\
Mixing & $0.644^{+0.019}_{-0.019}$ & $1.259^{+0.015}_{-0.015}$ & $0.164^{+0.014}_{-0.016}\,{}^{+0.576}_{-0.164}$ & $0.204^{+0.017}_{-0.016}\,{}^{+0.750}_{-0.204}$ & $0.225^{+0.036}_{-0.039}\,{}^{+0.830}_{-0.225}$ \\
PDG~\cite{ParticleDataGroup:2026mpi} & $0.643\pm0.019$ & $1.259\pm0.015$ & $<1.3$ & $<2.0$ & -- \\ \bottomrule
\end{tabular} \end{table*}

In Table \ref{tab:br-width}, we present the numerical results for the branching fractions of the $D_{(s)}, B \to V l^+\nu_l$ ($l=e, \mu$) decays and the partial widths of the $V \to e^+e^-$ decays. We compare the results obtained with (without) considering the $\phi$-$\omega$ mixing to the PDG average values. For the semileptonic decays, the first uncertainties arise from the LCSRs parameters ($M^2$ and $s_0$) as well as the nonperturbative input (particularly the Gegenbauer coefficients), and the second ones come from the mixing parameters. We find that the mixing effect is about $20 \%$ in the flavor-favored channels, for both charm and beauty decays. This observable indicates that the mixing mechanism depicted in Figure \ref{fig:D2phi-omega}(b) is, with high probability, a nonperturbative QCD effect. The OZI-suppressed channels $D \to \phi e^+ \nu_e$, $D_s \to \omega e^+ \nu_e$ and $B \to \phi l^+ \nu_l$ are sensitive to the mixing parameters, especially to the mixing angle, as expected. Hence, further measurements of these channels would substantially enrich our understanding of the breaking of $SU(3)$ flavor symmetry in the isoscalar vector meson sector. We note again that our study focuses on the breaking of $SU(3)$ flavor symmetry, manifesting in $\phi$-$\omega$ mixing, while leaving the weak annihilation mechanism for further investigation. For the electromagnetic decays, which are taken into account as the main constraint to determine the mixing parameters in the extraction via Eq. (\ref{eq:width-em-decay}), our results show excellent consistency with the data, and the uncertainty comes only from the mixing parameters. 

\section{Summary and outlook}\label{sec:conclu}

The breaking of $SU(3)$ flavor symmetry can be studied in a controlled way via $\phi$-$\omega$ mixing in the vector sector, in comparison with the mixing of isoscalar mesons in the pseudoscalar and scalar sectors. Inspired by this advantage, we study $\phi$-$\omega$ mixing in the semileptonic $D_{(s)}, B$ decays, where the transition form factors are calculated in the framework of LCSRs and the mixing parameters are subsequently obtained by matching the LCSRs calculations to the available data. In order to disentangle the mixing angle and the decay constants of the flavor basis states, we also take into account the data for the electromagnetic decays of the $\omega$ and $\phi$ mesons. 

The main result we obtain is a small mixing angle, $\varphi = -3.17^{+4.43}_{-3.69}$ Degree. Since precise data are available only for the flavor-favored semileptonic decays, such as $D \to \omega l^+ \nu_l$, $D_s \to \phi l^+ \nu_l$ and $B \to \omega l^+ \nu_l$, as well as for the electromagnetic decays $\phi, \omega \to e^+e^-$, that are not sensitive to the small mixing, our result, constrained mainly by the upper limit of the OZI-suppressed decays, still carries a large error. In addition, we extract the mass-multiplied longitudinal decay constants, which read $G_n^\parallel = 0.176^{+0.020}_{-0.025}$ GeV$^2$ and $G_s^\parallel = 0.225^{+0.009}_{-0.009}$ GeV$^2$, and the transverse decay constants, which read $f_n^\perp(1 {\rm GeV}) = 0.160^{+0.018}_{-0.014}$ GeV and $f_s^\perp(1 {\rm GeV}) = 0.233^{+0.007}_{-0.007}$ GeV. These parameters show good accuracy owing to the collinear interplay in the amplitudes of these decays. With these parameters, we predict the branching fractions of the OZI-suppressed decays $D \to \phi e^+ \nu_e$, $D_s \to \omega e^+ \nu_e$ and $B \to \phi l^+ \nu_l$, which read $(1.64^{+0.14}_{-0.16}\,{}^{+5.76}_{-1.64}) \times 10^{-6}$, $(2.04^{+0.17}_{-0.16}\,{}^{+7.50}_{-2.04}) \times 10^{-4}$ and $(2.25^{+0.36}_{-0.39}\,{}^{+8.30}_{-2.25}) \times 10^{-7}$, respectively. Obviously, these results depend heavily on the mixing angle. Among these, the CKM-favored decay $D_s \to \omega e^+ \nu_e$ is highly promising for measurement in the near future, and such evidence would shed light on the flavor-symmetry breaking. 

\acknowledgments

We thank 
Heng Ma and Yi-Hao Zhang for fruitful discussions regarding the fitting procedure. This work is supported by the National Key R$\&$D Program of China under Contracts No. 2023YFA1606000, the National Science Foundation of China (NSFC) under Contract No. 12575098, the Hunan Province Major Basic Research Projects under Grant No. 2026JC0006, and the Scientific Research Fund of Hunan Provincial Department under Grant No. 25B0090.

\appendix

\section{LCDAs of light vector mesons} \label{app:LCDAs}


We quote the definition of vector meson LCDAs from Refs. \cite{Ball:1998sk,Ball:1998ff}, where the high-twist distributions are systematically studied in QCD 
based on conformal expansion with meson and quark mass corrections taken into account. 

The two-particle LCDAs are defined as follows. 
\beq
&\langle V(p,\lambda) \vert {\bar q_1}(0) \gamma_\mu q_2(x) \vert 0 \rangle = f_V^\parallel m_V \int_0^1 du e^{i {\bar u} p \cdot x} \Big\{ \eta^\ast_\mu \left[ \phi_3^\perp(u) + \frac{m_V^2 x^2}{16} \phi_5^\perp(u) \right] \non
& \hspace{4.2cm} + p_\mu \frac{\eta^\ast \cdot x}{p \cdot x} \left[ \phi_2^\parallel(u) - \phi_3^\perp(u) + \frac{m_V^2 x^2}{16}  \left( \phi_4^\parallel(u) - \phi_5^\perp(u) \right) \right] \non
& \hspace{4.2cm} - \frac{(\eta^\ast \cdot x) m_V^2}{2 (p \cdot x)^2} x_\mu \Big[ \psi_4^\parallel(u) - 2 \phi_3^\perp(u) + \phi_2^\parallel(u) \Big] \Big\}\ , 
\label{eq:LCDAs-definition-1}\\
&\langle V(p,\lambda) \vert {\bar q_1}(0) \sigma_{\mu\nu} q_2(x) \vert 0 \rangle 
= - i f^\perp_V \int_0^1 du e^{i {\bar u} p \cdot x} \Big\{ \left( \eta^\ast_\mu p_\nu - \eta^\ast_\nu p_\mu \right) \left[ \phi_2^\perp(u) + \frac{m_V^2 x^2}{16} \phi_4^\perp(u) \right] \non
& \hspace{4.2cm} + \left( p_\mu x_\nu - p_\nu x_\mu \right) \frac{(\eta^\ast \cdot x) m_V^2}{(p \cdot x)^2} 
\left[ \phi_3^\parallel(u) - \frac{1}{2} \phi_2^\perp(u) - \frac{1}{2} \psi_4^\perp(u)\right]  \non
& \hspace{4.2cm} + \frac{m_V^2}{2(p \cdot x)}\left( \eta^\ast_\mu x_\nu - \eta^\ast_\nu x_\mu \right) \Big[ \psi_4^\perp(u) - \phi_2^\perp(u) \Big] \Big\}\ , 
\label{eq:LCDAs-definition-2}\\
&\langle V(p,\lambda) \vert {\bar q_1}(0) \gamma_\mu \gamma_5 q_2(x) \vert 0 \rangle 
=  \frac{ f_V^\parallel m_V \varepsilon_{\mu\nu\rho\sigma} \eta^{\ast \nu} p^\rho x^\sigma}{4} \int_0^1du e^{i {\bar u} p \cdot x} \left[ \tilde{\psi}_3^\perp(u) + \frac{m_V^2 x^2}{16} \tilde{\psi}_5^\perp(u) \right],
\label{eq:LCDAs-definition-2} \\
&\langle V(p,\lambda) \vert {\bar q_1}(0) q_2(x) \vert 0 \rangle =  \frac{i}{2} f_V^\perp (\eta^\ast \cdot x) m_V^2 \int_0^1du e^{i {\bar u} p \cdot x} \tilde{\psi}_3^\parallel(u).
\eeq
Table \ref{tab:LCDAs-twists-2p} collects the twist clarification of the two-particle LCDAs. In addition, three auxiliary distribution amplitudes are introduced:    
\beq \tilde{\psi}_3^\parallel(u) = \left( 1 - r_\parallel \delta_+ \right) \psi_3^\parallel(u), \quad 
\tilde{\psi}_3^\perp(u) = \left( 1 - r_\perp \delta_+ \right) \psi_3^\perp(u), \quad 
\tilde{\psi}_5^\perp(u) = \left( 1 - r_\perp \delta_+ \right) \psi_5^\perp(u), \eeq
with $r_\parallel = f_V^\parallel/f_V^\perp$, $r_\perp = f_V^\perp/f_V^\parallel$ and $\delta_\pm = \left( m_{q_2} \pm m_{q_1} \right)/m_V$. 

\begin{table}[b] 
\caption{Clarification of the two-particle LCDAs for the vector meson.} \label{tab:twist-two}\vspace{-4mm}
\setlength{\tabcolsep}{5pt}
\renewcommand{\arraystretch}{1.2}
\begin{center} 
\begin{tabular}{l | c c | c c c c | c c c c | c c} \hline
${\rm LCDAs}$ & $\phi_2^\parallel$ & $\phi_2^\perp$ & $\phi_3^\parallel$ & $\psi_3^\parallel$ & $\phi_3^\perp$ & $\psi_3^\perp$ & $\phi_4^\parallel$ & $\psi_4^\parallel$ & $\phi_4^\perp$& $\psi_4^\perp$ & $\phi_5^\perp$ & $\psi_5^\perp$  \nonumber\\ \hline
${\rm Twist}$ & 2 & 2 & 3 & 3 & 3 & 3 & 4 & 4 & 4 & 4 & 5 & 5 \nonumber\\ \hline
${\rm Dirac \, structure}$ & $\gamma_\mu$ & $\sigma_{\mu\nu}$ & $\sigma_{\mu\nu}$ & ${\bf 1}$ & $\gamma_\mu$ & $\gamma_\mu \gamma_5$ & $\gamma_\mu$ & $\gamma_\mu$ & $\sigma_{\mu\nu}$ & $\sigma_{\mu\nu}$ & $\gamma_\mu $ & $\gamma_\mu \gamma_5$ \nonumber\\ \hline
${\rm Expression}$ & {\rm (\ref{eq:phi2})} & {\rm (\ref{eq:phi2})} & {\rm (\ref{eq:phi3para})} & {\rm (\ref{eq:psi3para})} & {\rm (\ref{eq:phi3perp})} & {\rm (\ref{eq:psi3perp})} & {\rm (\ref{eq:phi45})} & {\rm (\ref{eq:psi4})} & {\rm (\ref{eq:phi45})} & {\rm (\ref{eq:psi4})} & {\rm (\ref{eq:phi45})} & {\rm (\ref{eq:phi45})}  \nonumber\\ \hline
\end{tabular} \end{center} \label{tab:LCDAs-twists-2p}
\end{table} 

The LCDAs $\boldsymbol{\phi} = \{ \phi_2^\parallel, \phi_2^\perp, \phi_3^\parallel, \phi_3^\perp, \psi_3^\parallel, \psi_3^\perp, \psi_4^\parallel, \psi_4^\perp \}$ satisfy the normalizations $\int_0^u \boldsymbol{\phi}(u^\prime) du^\prime \Big\vert_{u=1} = 1$. We take the truncation at the second order for the leading twist LCDAs, 
\beq \phi_2^{\parallel(\perp)}(u) = 6u(1-u) \left[ 1 + a_2^{\parallel(\perp)} C_2^{3/2}(2u-1) \right]. \label{eq:phi2} \eeq
The twist-3 DAs contributed from the leading twist DAs are quoted as \cite{Ball:1998sk}
\beq &&\tilde{\psi}_3^\parallel(u) = {\bar u} \int_0^u du^\prime \frac{\Psi^\parallel_2(u^\prime)}{{\bar u}^\prime} + u \int_u^1 du^\prime \frac{\Psi^\parallel_2(u^\prime)}{u^\prime} + 6 u {\bar u} \left[ \frac{5}{18} \omega_3^\perp C_2^{3/2}(2u-1) \right], \label{eq:psi3para} \nonumber\\
&&\phi_3^\parallel(u) = \frac{2u-1}{2} \int_0^u du^\prime \frac{\Psi^\parallel_2(u^\prime)}{{\bar u}^\prime} - \frac{2u-1}{2} \int_u^1 du^\prime \frac{\Psi^\parallel_2(u^\prime)}{u^\prime} \non
&& \hspace{1.2cm} + \frac{5}{8} \omega_3^\perp \left[ 3 - 30(2u-1)^2 + 35 (2u-1)^4 \right] 
+ r_\parallel \delta_+ \phi_2^\parallel(u), \label{eq:phi3para} \non
&&\tilde{\psi}_3^\perp(u) = {\bar u} \int_0^u du^\prime \frac{\Psi^\perp_2(u^\prime)}{{\bar u}^\prime} + u \int_u^1 du^\prime \frac{\Psi^\perp_2(u^\prime)}{u^\prime} + 6 u {\bar u} \left[ \frac{10}{9} \zeta_3^\parallel + \frac{5}{12} \left( \omega_3^\parallel - \frac{\tilde{\omega}_3^\parallel}{2} \right) \right] C_2^{3/2}(2u-1), \label{eq:psi3perp} \non
&&\phi_3^\perp(u) = \frac{1}{4} \int_0^u du^\prime \frac{\Psi^\perp_2(u^\prime)}{{\bar u}^\prime} 
+ \frac{1}{4} \int_u^1 du^\prime \frac{\Psi^\perp_2(u^\prime)}{u^\prime} + 5 \zeta_3^\parallel \left[ 3 (2u-1)^2 - 1 \right]\non
&& \hspace{1.2cm} + \frac{15}{32} \left( \omega_3^\parallel - \frac{\tilde{\omega}_3^\parallel}{2}\right) \left[ 3 - 30 (2u-1)^2 + 35 (2u-1)^4 \right] + r_\perp \delta_+ \phi_2^\perp(u), \label{eq:phi3perp} \eeq
with the auxiliary functions 
\beq &&\Psi^\parallel_2(u^\prime) = 2 \phi_2^\perp(u^\prime) + r_\parallel \left[ \frac{\left(2 u^\prime - 1\right)}{2} \delta_+  + \frac{\delta_-}{2} \right] \frac{\partial \phi_2^\parallel(u^\prime)}{\partial u^\prime} - r_\parallel \delta_+ \phi_2^\parallel(u^\prime), \non
&&\Psi^\perp_2(u^\prime) = 2 \phi_2^\parallel(u^\prime) + r_\perp \left[ \delta_+ (2 u^\prime -1) + \delta_- \right] \frac{\partial \phi_2^\perp(u^\prime)}{\partial u^\prime}.\label{eq:psi2to3} \eeq
The twist-4 LCDAs, in the asymptotic limit, are given by 
\beq \psi_4^\parallel(u) = 6 u {\bar u}, \quad\, \psi_4^\perp(u) = 6 u {\bar u}. \label{eq:psi4} \eeq

The LCDAs $\boldsymbol{\phi^\prime} = \{ \phi_4^\parallel, \phi_4^\perp, \phi_5^\perp, \psi_5^\perp \}$, on the other hand, are not subject to a particular normalization, but satisfy the relation $\int_0^u du^\prime \left( \phi_4^\parallel - \phi_5^\perp \right) \big\vert_{u=1} = 0$. These LCDAs are related to the LCDAs $\boldsymbol{\phi}$ \cite{Bharucha:2015bzk}, at first order of ${\cal O}(m_V^2)$ expansion, by  
\beq &&\phi_4^\parallel(u) = - 4 \int_0^u du^\prime \left[ (2 u^\prime -1) \phi_2^\parallel(u^\prime) \right] 
+ 4 \int_0^u du^\prime \int_0^{u^\prime} du^{\prime\prime} 
\left[ 4\phi_3^\perp(u^{\prime\prime}) - \psi_4^\parallel(u^{\prime\prime}) - 3 \phi_2^\parallel(u^{\prime\prime}) \right],  \nonumber\\
&&\phi_4^\perp(u) = - 4 \int_0^u du^\prime \left[ (2 u^\prime -1) \phi_2^\perp(u^\prime) \right] 
+ 4 \int_0^u du^\prime \int_0^{u^\prime} du^{\prime\prime} \left[ \psi_4^\perp(u^{\prime\prime}) - \phi_2^\perp(u^{\prime\prime}) \right],  \nonumber\\
&&\phi_5^\perp(u) = - 4 \int_0^u du^\prime \left[ (2 u^\prime -1) \phi_3^\perp(u^\prime) \right], \qquad 
\psi_5^\perp(u) = - 4 \int_0^u du^\prime \left[ (2 u^\prime -1) \psi_3^\perp(u^\prime) \right]. \label{eq:phi-phip-relations} \eeq
In the asymptotic limit, the LCDAs $\boldsymbol{\phi^\prime}$ can be read from Eq. (\ref{eq:phi-phip-relations}) as 
\beq \phi_4^\parallel(u) = 24 u^2 {\bar u}^2, \quad \phi_4^\perp(u) = 12 u^2 {\bar u}^2, \quad
\phi_5^\perp(u) = 6 u {\bar u} \left( 1 - u {\bar u} \right) \,, \quad \psi_5^\perp(u) = 12 u^2 {\bar u}^2. \label{eq:phi45}\eeq

\begin{table}[t] \vspace{-4mm}
\caption{Clarification of the three-particle LCDAs for the vector meson.} \vspace{-4mm}
\setlength{\tabcolsep}{5pt}
\renewcommand{\arraystretch}{1.2}
\begin{center} 
\begin{tabular}{l | c c c | c c c c c c c c}\hline
${\rm LCDAs}$ & ${\cal V}$ & ${\cal A}$ & ${\cal T}$ & ${\cal S}$ & $\tilde{\cal S}$ & $T_1^{(4)}$ & 
$T_2^{(4)}$ & $T_3^{(4)}$ & $T_4^{(4)}$ \nonumber\\ \hline
${\rm Twist}$ & 3 & 3 & 3 & 4 & 4 & 4 & 4 & 4 & 4 \nonumber\\ \hline 
${\rm Dirac \, structure}$ & $\gamma_\mu$ & $\gamma_\mu \gamma_5$ & $\sigma_{\mu\nu}$ & ${\bf 1}$ & $\gamma_5$ & $\sigma_{\mu\nu}$ & $\sigma_{\mu\nu}$ & $\sigma_{\mu\nu}$ & $\sigma_{\mu\nu}$ \nonumber\\ \hline
${\rm Expression}$ & {\rm (\ref{eq:LCDAs3pt3})} & {\rm (\ref{eq:LCDAs3pt3})} & {\rm (\ref{eq:LCDAs3pt3})} & {\rm (\ref{eq:LCDAs3pt4})} & {\rm (\ref{eq:LCDAs3pt4})} & {\rm (\ref{eq:LCDAs3pt4})} & {\rm (\ref{eq:LCDAs3pt4})} & {\rm (\ref{eq:LCDAs3pt4})} & {\rm (\ref{eq:LCDAs3pt4})} \nonumber\\ \hline
\end{tabular} \end{center} \label{tab:LCDAs-twists-3p} \end{table}

The three-particle LCDAs are defined by 
\beq &~&\langle V(p,\lambda) \vert \bar{q}_1(0) g G_{\mu\nu} (\bar{v}x) \sigma_{\alpha\beta} q_2(x)\vert0\rangle \non 
&=& f_V^\perp m_V^2 \frac{\eta^\ast \cdot x}{2p \cdot x} \left[ p_\alpha p_\mu g_{\beta\nu}^\perp - p_\beta p_\mu g_{\alpha\nu}^\perp - p_\alpha p_\nu g_{\beta\mu}^\perp + p_\beta p_\nu g_{\alpha\mu}^\perp \right] \mathcal{T}(\bar{v},px) \non
&+& f_V^\perp m_V^2 \left[ p_\alpha \eta^\ast_{\perp\mu} g_{\beta\nu}^\perp - p_\beta \eta^\ast_{\perp\mu} g_{\alpha\nu}^\perp - p_\alpha \eta^\ast_{\perp\nu} g_{\beta\mu}^\perp + p_\beta \eta^\ast_{\perp\nu} g_{\alpha\mu}^\perp \right] T_1^{(4)}(\bar{v},px) \non
&+& f_V^\perp m_V^2 \left[ p_\mu \eta^\ast_{\perp\alpha} g_{\beta\nu}^\perp - p_\mu \eta^\ast_{\perp\beta} g_{\alpha\nu}^\perp - p_\nu \eta^\ast_{\perp\alpha} g_{\beta\mu}^\perp + p_\nu \eta^\ast_{\perp\beta} g_{\alpha\mu}^\perp \right] T_2^{(4)}(\bar{v},px) \non
&+& \frac{f_V^\perp m_V^2}{p \cdot x}
\left[ p_\alpha p_\mu \eta^\ast_{\perp\beta} x_\nu - p_\beta p_\mu \eta^\ast_{\perp\alpha} x_\nu - p_\alpha p_\nu \eta^\ast_{\perp\beta} x_\mu + p_\beta p_\nu \eta^\ast_{\perp\alpha} x_\mu \right] T_3^{(4)}(\bar{v},px) \non
&+& \frac{f_V^\perp m_V^2}{p \cdot x}
\left[ p_\alpha p_\mu \eta^\ast_{\perp\nu} x_\beta - p_\beta p_\mu \eta^\ast_{\perp\nu} x_\alpha - p_\alpha p_\nu \eta^\ast_{\perp\mu} x_\beta + p_\beta p_\nu \eta^\ast_{\perp\mu} x_\alpha \right] T_4^{(4)}(\bar{v},px), \label{eq:LCDAS-definition4} \\
&~&\langle V(p,\lambda) \vert \bar{q}_1(0) g \tilde{G}_{\mu\nu}(\bar{v}x) \gamma_\alpha \gamma_5 q_2(x) \vert 0\rangle \non
&=& f_V^\parallel m_V \Big[ 
- p_\alpha (p_\mu \eta^\ast_{\perp\nu} - p_\nu \eta^\ast_{\perp\mu}) \mathcal{A}(\bar{v},px) 
+ m_V^2 \frac{\eta^\ast \cdot x}{p \cdot x}(p_\mu g^\perp_{\alpha\nu} - p_\nu g^\perp_{\alpha\mu}) \tilde{\Phi}(\bar{v},px) \non
&+& m_V^2 \frac{\eta^\ast \cdot x}{(p \cdot x)^2} p_\alpha (p_\mu x_\nu - p_\nu x_\mu) \tilde{\Psi}(\bar{v},px) \Big], \label{eq:LCDAS-definition7}\\
&~&\langle V(p,\lambda) \vert \bar{q}_1(0)g G_{\mu\nu}(\bar{v}x)\gamma_\alpha q_2(x) \vert 0\rangle \non
&=& i f_V^\parallel m_V \Big[ 
- p_\alpha (p_\mu \eta^\ast_{\perp\nu} - p_\nu \eta^\ast_{\perp\mu}) \mathcal{V}(\bar{v},px) 
+ m_V^2 \frac{\eta^\ast \cdot x}{p \cdot x}(p_\mu g^\perp_{\alpha\nu} - p_\nu g^\perp_{\alpha\mu}) \Phi(\bar{v},px) \non
&+& m_V^2 \frac{\eta^\ast \cdot x}{(p \cdot x)^2} p_\alpha (p_\mu x_\nu - p_\nu x_\mu) \Psi(\bar{v},px) \Big], \label{eq:LCDAS-definition8}\\
&~&\langle V(p,\lambda) \vert \bar{q}_1(0)g G_{\mu\nu}(\bar{v}x)q_2(x) \vert 0\rangle 
= -i f_V^\perp m_V^2 (\eta^\ast_{\perp\mu} p_\nu - \eta^\ast_{\perp\nu} p_\mu) S(\bar{v},px),
\label{eq:LCDAS-definition5}\\
&~&\langle V(p,\lambda) \vert \bar{q}_1(0)ig \tilde{G}_{\mu\nu}(\bar{v}x)\gamma_5 q_2(x) \vert 0\rangle 
= - i f_V^\perp m_V^2 (\eta^\ast_{\perp\mu} p_\nu - \eta^\ast_{\perp\nu} p_\mu) \tilde{S}(\bar{v},px).
\label{eq:LCDAS-definition6} \eeq
Table \ref{tab:LCDAs-twists-3p} collects the twist clarification of the three-particle LCDAs. 
The auxiliary functions are introduced as 
\beq \mathcal{T}(\bar{v},px)
=\int\mathcal{D}\underline{\alpha}e^{ipx(\alpha_2+\bar{v}\alpha_3)}\mathcal{T}(\alpha_i). \eeq 
The twist-3 and twist-4 LCDAs associated to three-particle configuration read as 
\beq && \mathcal{V}(\alpha_1,\alpha_3)
=540 \, \zeta_3^\parallel\omega_3^V\left(\alpha_1-(1-\alpha_1-\alpha_3)\right)\alpha_1(1-\alpha_1-\alpha_3)\alpha_3^2,\non
&& \mathcal{A}(\alpha_1,\alpha_3)
=360 \, \zeta_3^\parallel\alpha_1(1-\alpha_1-\alpha_3)\alpha_3^2[1+\omega_3^A\frac{1}{2}(7\alpha_3-3)],\non
&& \mathcal{T}(\alpha_1,\alpha_3)
=540 \, \zeta_3^\parallel\omega_3^T\left(\alpha_1-(1-\alpha_1-\alpha_3)\right)\alpha_1(1-\alpha_1-\alpha_3)\alpha_3^2, \label{eq:LCDAs3pt3} \eeq
and 
\beq && S(\alpha_1,\alpha_3)
= 30\zeta_4^T(1-\alpha_3)\alpha_3^2,\qquad 
\tilde{S}(\alpha_1,\alpha_3)
= 30 \, \tilde{\zeta}_4^T(1-\alpha_3)\alpha_3^2,\non
&& T_1^{(4)}(\alpha_1,\alpha_3)=
T_3^{(4)}(\alpha_1,\alpha_3)=0,\qquad
T_2^{(4)}(\alpha_1,\alpha_3)
=30 \, \tilde{\zeta}_4^T
\left[ \alpha_1-(1-\alpha_1-\alpha_3) \right]\alpha_3^2,\non
&& T_4^{(4)}(\alpha_1,\alpha_3)
=-30 \, \zeta_4^T
\left[ \alpha_1-(1-\alpha_1-\alpha_3) \right]\alpha_3^2,\non
&& \tilde{\Phi}(\alpha_1,\alpha_3)
= 10 \, (-\zeta_3^\parallel+\zeta_4 )(1-\alpha_3) \alpha_3^2,\qquad 
\tilde{\Psi}(\alpha_1,\alpha_3) 
= 40 \, (2 \zeta_3^\parallel+\zeta_4) \alpha_1(1-\alpha_1-\alpha_3)\alpha_3,\non
&& \Phi(\alpha_1,\alpha_3)
=10 \, (-\zeta_3^\parallel+\zeta_4) \left[(1-\alpha_1-\alpha_3)-\alpha_1 \right] \alpha_3^2,\qquad 
\Psi(\alpha_1,\alpha_3) =0.
\label{eq:LCDAs3pt4} \eeq

\section{The LCSRs result of $D \to V$ transition form factors} \label{app:D2VFF-LCSRs}

We present here the LCSRs results for the invariant amplitudes, $C^V, C^{A_1}, C^{A_3}$ and $C^{A_{23}}$, defined in Eq. (\ref{eq:correlator-decomp}) for the correlation function. 
\beq &&C^V=\int_0^1\mathrm{d} u\,\Bigg[
 -\frac{f_V^\perp m_c \phi_2^\perp(u)}{2\Delta}
 +\frac{m_V^2 f_V^\perp m_c \phi_4^\perp(u)}{8}
  \left(\frac{1}{\Delta^2}+\frac{2m_c^2}{\Delta^3}\right)
 -\frac{m_c^2 f_V^\parallel m_V \widetilde\psi_3^\perp(u)}{4\Delta^2} \non 
&& \hspace{0.5cm} +\frac{3m_c^4 f_V^\parallel m_V^3 \widetilde\psi_5^\perp(u)}{8\Delta^4}\Bigg] 
 - f_V^\perp m_V^2m_c\int_0^1\mathrm{d} u\int\mathcal D\alpha_i\,\Bigg\{
 \frac{\mathcal S(\alpha_i)-(1-2v)\widetilde{\mathcal S}(\alpha_i)}{2\Box^2} \non 
&& \hspace{0.5cm} +\frac{T_1^{(4)}(\alpha_i)-T_2^{(4)}(\alpha_i)+T_3^{(4)}(\alpha_i)-T_4^{(4)}(\alpha_i)}{2\Box^2} \non
&& \hspace{0.5cm} -\left(1+\frac{m_c^2-q^2+(\alpha_1+v\alpha_3)^2m_V^2}{\Box}\right) \frac{2v\big[T_3^{(4)}(\bar\alpha_1,\alpha_3)-T_4^{(4)}(\bar\alpha_1,\alpha_3)\big]}{(\alpha_1+v\alpha_3)\Box^2}\Bigg\}, \non
&& C^{A_1}=\int_0^1\mathrm{d} u\,\Bigg\{
 \frac{m_c^2 f_V^\parallel m_V}{m_D^2-m_V^2}
 \Bigg[-\frac{\phi_3^\perp(u)}{\Delta}
       +\frac{m_c^2m_V^2 \phi_5^\perp(u)}{2\Delta^3}
       +\frac{m_V^2}{\Delta^2}
        I_2\!\left[\psi_4^\parallel-2\phi_3^\perp+\phi_2^\parallel\right](u)\Bigg] \non
&& \hspace{0.5cm} +\frac{f_V^\perp m_c}{m_D^2-m_V^2}\Bigg[ \left(1-\frac{m_c^2-q^2+u^2m_V^2}{\Delta}\right)\frac{\phi_2^\perp(u)}{2u}
 -\left(\frac{1}{\Delta}+\frac{m_c^2+q^2-u^2m_V^2}{\Delta^2}\right.  \non
&& \hspace{0.5cm} \left. -\frac{2m_c^2(m_c^2-q^2+u^2m_V^2)}{\Delta^3}\right) \frac{m_V^2\phi_4^\perp(u)}{8u}
+\left(\frac{1}{\Delta}+\frac{2m_c^2}{\Delta^2}\right)
\frac{m_V^2}{2}I_1[\psi_4^\perp-\phi_2^\perp](u) \non
&& \hspace{0.5cm} -\left(\frac{1}{\Delta}-\frac{m_c^2-q^2+u^2m_V^2}{\Delta^2}\right) \frac{m_V^2}{u}
 I_2\!\left[\phi_3^\parallel-\frac{\phi_2^\perp}{2}-\frac{\psi_4^\perp}{2}\right](u)-\frac{m_V^2}{2\Delta}\widetilde\psi_3^\parallel(u)\Bigg]\Bigg\} \non
&& \hspace{0.5cm} -\frac{f_V^\perp m_V^2m_c}{m_D^2-m_V^2}
 \int_0^1\mathrm{d} u\int\mathcal D\alpha_i
 \left(1+\frac{m_c^2-q^2+(\alpha_1+v\alpha_3)^2m_V^2}{\Box}\right) \non
&& \hspace{0.5cm} \times\Bigg\{
 \frac{(1-2v)\mathcal S(\alpha_i)-\widetilde{\mathcal S}(\alpha_i)}{2(\alpha_1+v\alpha_3)\Box}
 +\frac{T_1^{(4)}(\alpha_i)-(1-2v)T_2^{(4)}(\alpha_i)
       +T_3^{(4)}(\alpha_i)-(1-2v)T_4^{(4)}(\alpha_i)}
      {2(\alpha_1+v\alpha_3)\Box} \non
&& \hspace{0.5cm} -\left(1+\frac{m_c^2-q^2+(\alpha_1+v\alpha_3)^2m_V^2}{\Box}\right)
 \frac{2v\big[T_3^{(4)}(\bar\alpha_1,\alpha_3)+T_4^{(4)}(\bar\alpha_1,\alpha_3)\big]}
      {(\alpha_1+v\alpha_3)^2\Box}\Bigg\}, \non
&& C^{A_3}=\int_0^1\mathrm{d} u\,\Bigg\{
 \frac{4m_c^2 f_V^\parallel m_V^3}{\Delta^3}
 I_2[\psi_4^\parallel-2\phi_3^\perp+\phi_2^\parallel](u)-4f_V^\perp m_c\Bigg[\frac{m_V^2}{4\Delta^2}
 \big(I_1[\psi_4^\perp-\phi_2^\perp](u)+\widetilde\psi_3^\parallel(u)\big) \non
&& \hspace{0.5cm} +\left(1-\frac{m_c^2-q^2+u^2m_V^2}{\Delta}\right) \frac{m_V^2}{u\Delta^2}
 I_2\!\left[\phi_3^\parallel-\frac{\phi_2^\perp}{2}-\frac{\psi_4^\perp}{2}\right](u)\Bigg]\Bigg\}, \non
&& C^{A_{23}}=\int_0^1\mathrm{d} u\,\Bigg\{
 m_c^2 f_V^\parallel m_V\Bigg[
 \frac{I_1[\phi_2^\parallel-\phi_3^\perp](u)}{\Delta^2}
 +\frac{2m_V^2u}{\Delta^3} I_2[\psi_4^\parallel-2\phi_3^\perp+\phi_2^\parallel](u) \non 
&& \hspace{0.5cm} -\frac{3m_c^2m_V^2}{2\Delta^4}I_1[\phi_4^\parallel-\phi_5^\perp](u)\Bigg] 
+ f_V^\perp m_c\Bigg[
 \frac{\phi_2^\perp(u)}{2\Delta}-\frac{m_V^2u}{2\Delta^2}I_1[\psi_4^\perp-\phi_2^\perp](u) -\frac{m_V^2u}{2\Delta^2}\widetilde\psi_3^\parallel(u) \non
&& \hspace{0.5cm} -\frac{m_V^2}{8}\left(\frac{1}{\Delta^2}+\frac{2m_c^2}{\Delta^3}\right)\phi_4^\perp(u) -\left(\frac{3m_V^2}{\Delta^2}+\frac{2m_V^2(m_c^2+q^2-u^2m_V^2)}{\Delta^3}\right) \non
&& \hspace{0.5cm} \times I_2\!\left[\phi_3^\parallel-\frac{\phi_2^\perp}{2}-\frac{\psi_4^\perp}{2}\right](u)\Bigg]\Bigg\} + f_V^\parallel m_V^3m_c^2\int_0^1\mathrm{d} u\int\mathcal D\alpha_i\,\Bigg[ \frac{4\big[\Phi(\bar\alpha_1,\alpha_3)-\widetilde\Phi(\bar\alpha_1,\alpha_3)\big]}{\Box^3} \non
&& \hspace{0.5cm} +\frac{6}{\alpha_1+v\alpha_3}
 \left(1+\frac{m_c^2-q^2+(\alpha_1+v\alpha_3)^2m_V^2}{\Box}\right)\frac{\Psi(\bar{\bar\alpha}_1,\alpha_3)-\widetilde\Psi(\bar{\bar\alpha}_1,\alpha_3)}{\Box^3}\Bigg] \non
&& \hspace{0.5cm} + f_V^\perp m_V^2m_c \int_0^1 du\int D\alpha_i\,\frac{(1-2v)[\mathcal S(\alpha_i)-T_2^{(4)}(\alpha_i)] -\widetilde{\mathcal S}(\alpha_i)-T_4^{(4)}(\alpha_i) -2v\mathcal T(\alpha_1, \alpha_3)}{2\Box^2}.\label{eq:c1234} \eeq

The invariant amplitudes $C^i$ involve two types of integrals,
\beq &&{\cal I}_n = \int_0^1 du \frac{{\cal F}(u)}{\triangle^n} = \int_0^1 \frac{du}{u^n} \frac{{\cal F}(u)}{ \left[s_2(u,q^2) - (p+q)^2 \right]^n}, \non
&&{\cal I}'_n = \int {\cal D}\alpha_i \frac{{\cal F}'(u)}{\square^n} = (-1)^n \int \frac{{\cal D}\alpha_i}{\left( \alpha_1 + v \alpha_3\right)^n} \frac{{\cal F}'(u)}{ \left[s_3(\alpha_i,q^2) - (p+q)^2\right]^n}, \label{eq:integral-master}\eeq
where the large virtualities entering in the two-particle and three-particle contributions are $\Delta=-(q+up)^2+m_c^2$ and $\Box=\big[q+(\alpha_1+v\alpha_3)p \big]^2-m_c^2$, respectively, the off-shell functions read as
\beq &&s_2(u,q^2)=\frac{m_c^2-q^2}{u}+q^2+(1-u)m_V^2,\non
&&s_3(\alpha_i,q^2)=\frac{m_c^2-(1-\alpha_1-v\alpha_3)q^2}
{\alpha_1+v\alpha_3}+(1-\alpha_1-v\alpha_3)m_V^2.
\label{eq:off-shellness} \eeq
The integral measure of the contribution from three-particle LCDAs is 
\beq \int\mathcal D\alpha_i
 &\equiv \int_0 ^ u \mathrm{d} \alpha_1
\int_0^{1-u}\frac{\mathrm{d}\alpha_2}{1-\alpha_1-\alpha_2},
\qquad \alpha_3 = 1- \alpha_1-\alpha_2,\qquad v = \frac{u-\alpha_1}{\alpha_3}. \label{eq:measure}\eeq 
To express the invariant amplitudes in Eq. (\ref{eq:c1234}), we further introduce a set of auxiliary distribution functions:
\beq &&I_1[\boldsymbol{\phi}](u) = \int_0^u du' \boldsymbol{\phi}(u'), \qquad I_2[\boldsymbol{\phi}](u)=\int_0^u du'\int_0^{u'} du'' \boldsymbol{\phi}(u''),\non
&&\Phi({\bar \alpha}_1, \alpha_3) = \int_0^{\alpha_1} d \alpha'_1 \Phi(\alpha'_1,\alpha_3), \qquad
\Psi({\bar{\bar \alpha}}_1, \alpha_3) = \int_0^{\alpha_1} d \alpha'_1 \int_0^{\alpha'_1} d \alpha^{''}_1 \Psi(\alpha''_1,\alpha_3). \eeq

The invariant amplitudes collected in Eq. (\ref{eq:c1234}) can be smoothly translated into the $D \to V$ transition form factors by implementing the subtracted Borel transformations in Eq. (\ref{eq:B2VFF-LCSRs}). 
\beq &&{B}_1 \equiv {\hat {\rm B}}_{M^2,s_0}[\mathcal{I}_1]=\int_{u_0}^1\mathrm{d}u\,\frac{\mathcal{F}(u)}{u}e^{-s_2(u,q^2)/M^2}, \non 
&&{B}_n \equiv {\hat {\rm B}}_{M^2,s_0}[\mathcal{I}_n]
=\frac{1}{(n-1)!} \left(-\frac{\partial}{\partial m_c^2}\right)^{n-1}B_1. \label{eq:Borel-trans} \eeq
The explicit expressions for $n=2,3,4$ are given by
\beq &&B_2=\int_{u_0}^1\mathrm{d}u\,\frac{\mathcal{F}(u)}{M^2u^2}e^{-s_2(u,q^2)/M^2} +\frac{\mathcal{F}_0}{D_0}e^{-s_0/M^2},\non 
&&B_3=\frac12\left[\int_{u_0}^1\mathrm{d}u\,
\frac{\mathcal{F}(u)}{M^4u^3}e^{-s_2(u,q^2)/M^2} +\frac{(1+\chi_0+\eta_0)\mathcal{F}_0-u_0\mathcal{F}'_0}{D_0^2} e^{-s_0/M^2}\right],\non 
&&B_4=\frac16\Bigg[\int_{u_0}^1\mathrm{d}u\,
\frac{\mathcal{F}(u)}{M^6u^4}e^{-s_2(u,q^2)/M^2}
+\frac{e^{-s_0/M^2}}{D_0^3}\Big\{[2+2\chi_0+\chi_0^2+(3+\chi_0)\eta_0+3\eta_0^2]\mathcal{F}_0 \non
&& -u_0(2+\chi_0+3\eta_0)\mathcal{F}'_0 +u_0^2\mathcal{F}''_0\Big\}\Bigg],  \label{eq:Borel-trans-1}\eeq 
where $D(u)=m_c^2-q^2+u^2m_V^2$, $D_0 \equiv D(u_0)$ and $\mathcal{F}_0 \equiv \mathcal{F}(u_0)$, with the dimensionless variables defined as $\chi_0 \equiv D_0/(u_0M^2)$ and $\eta_0 \equiv 2u_0^2m_V^2/D_0$. 
In addition, $\mathcal{F}^\prime_0$ denotes the derivative of the full numerator function with respect to $u$, evaluated at $u=u_0$. The lower limit of the integral variable, $u_0$,  is determined by the continuum threshold condition $s_2(u_0,q^2) = s_0$. 
A similar procedure can be applied to the three-particle contributions by introducing the effective momentum fraction ${\cal U} = \alpha_1+v\alpha_3$. In this case, the effective numerator function $\mathcal{F}({\cal U})$ incorporates the integrations over $\alpha_1$ and $\alpha_2$ with their corresponding ${\cal U}$-dependent integration limits.

\bibliography{references} 

\end{document}